\documentclass[amsmath,amssymb,twocolumn,aps,prb,10pt,floatfix]{revtex4-2}

\usepackage{graphicx}
\usepackage{color}
\usepackage{bm}
\usepackage{braket}
\usepackage{multirow}
\usepackage{booktabs}
\usepackage{hyperref}
\hypersetup{backref=true, colorlinks=true, linkcolor=blue, citecolor=blue, urlcolor=blue}

\newcommand{\Ebar}{\bar E}

\begin{document}

\title{Orbital contribution to the inverse Faraday effect of metals\\ from the modern theory of orbital magnetization}

\author{Shashi B. Mishra}
\email{mshashi125@gmail.com}
\affiliation{Mechanical Engineering, University of California, Riverside, California 92521, USA}
\thanks{Current address: Department of Electrical and Computer Engineering, University of Maryland, College Park, Maryland 20742, USA}

\date{\today}

\begin{abstract}
    We formulate a gauge-covariant theory of the interband orbital inverse Faraday effect in metals by combining the light-induced density matrix with the self-rotation and itinerant Berry-curvature moments of the modern theory of orbital magnetization. The resulting orbital-moment matrix reproduces the equilibrium orbital magnetization at zero temperature. For the field-driven state, we retain the itinerant energy weight and use the Fermi energy of the surrounding unilluminated metal as the reservoir reference. Applying this formalism to $29$ nonmagnetic transition-metal phases, we find that orbital responses can exceed spin responses by up to three orders of magnitude (reaching a factor of $\sim 2\times10^3$ at a photon energy of $2.5$~eV), with the itinerant contribution dominating in most phases. This large orbital-to-spin ratio arises from electron--hole asymmetry; whereas the spin moments of photoexcited electrons and holes nearly cancel, their itinerant orbital moments can reinforce one another. Across the transition-metal series, the peak orbital response generally decreases with increasing $d$-shell filling. Finally, we identify distinct material-dependent mechanisms across representative metals. In Au, the resonant response scales inversely with linewidth, consistent with interband magnetization injection, whereas in W, a substantial response persists at finite linewidth even without spin--orbit coupling due to coherences between nearly degenerate bands.
\end{abstract}

\maketitle

\section{\label{sec:intro}Introduction}

\begin{figure}[!t]
\centering
\includegraphics[width=\columnwidth]{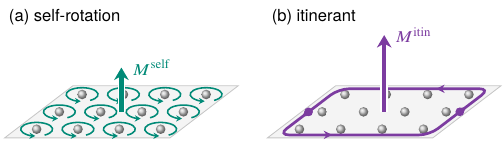}
\caption{\label{fig:schematic} Schematic illustration of self-rotation and itinerant contributions to orbital magnetization (Eq.~\eqref{eq:mhat}). (a) Self-rotation of Bloch wave packets about their centers. (b) Boundary circulation illustrating the itinerant contribution, associated with the energy-weighted Berry curvature. Curved arrows illustrate circulation, and vertical arrows indicate the corresponding magnetic moments.}
\end{figure}

Circularly polarized (CP) light can induce a static magnetization in a solid through the inverse Faraday effect (IFE)~\cite{Pitaevskii1960,van1965,Pershan1966}. In metals, this magnetization has spin and orbital components. The spin response can be calculated as the expectation value of the spin magnetic-moment operator from first principles for nonmagnetic~\cite{Shashi2023,Mishra2025} and magnetic~\cite{Berritta2016,Scheid2019,magnetic_paper} metals. The orbital response is more subtle because the position operator cannot be used directly between extended Bloch states in the same way as a local spin operator. The modern theory of orbital magnetization resolves this difficulty~\cite{Thonhauser_2005,Xiao_2005,Ceresoli_2006,Shi_2007,Lopez2012}. In its wave-packet form, the bulk moment separates into the self-rotation of a Bloch wave packet about its center and an itinerant contribution, the Berry curvature weighted by the energy relative to the chemical potential~\cite{Xiao2010} [Fig.~\ref{fig:schematic}]. 

First-principles calculations of the orbital IFE have generally used atom-centered orbital moments~\cite{Battiato2014,Berritta2016,Adamantopoulos2025}, while free-electron, semiclassical, and model approaches describe other aspects of the response~\cite{HERTEL2006L1,Hurst2018,gao2020topological,Sharma2024,Topp2022,Tazuke2025,Yoshida2026,Hasan2026,Lin2026}. The modern theory has been extended to static electric-field-induced orbital magnetization in insulators~\cite{Andrei_2011}, and gauge-covariant orbital operators have been developed for the orbital Hall effect and the magnetic susceptibility of metals~\cite{Sastges2026,Ahuja2026}. However, the itinerant Berry-curvature contribution has not been incorporated into a gauge-covariant first-principles calculation of the orbital IFE in metals. Such a description is needed to assess the spin and orbital contributions to the IFE and to interpret magneto-optical measurements~\cite{Ortiz2023} and light-induced orbital moments and torques~\cite{Choi2019,Nukui2025}.

Here we combine the second-order light-induced density matrix with a gauge-covariant orbital-moment matrix that includes self-rotation and itinerant Berry-curvature contributions. The orbital-moment matrix transforms covariantly under rotations within degenerate Bloch subspaces, so that the induced orbital magnetization is gauge invariant. For the zero-temperature equilibrium density matrix, the resulting magnetization reduces to the modern-theory expression. Unlike the self-rotation, the itinerant term depends on a reference chemical potential, which a general light-driven population does not uniquely define. For the driven state we take the Fermi energy of the surrounding unilluminated metal as this reference.

Within this formalism, the itinerant term is the largest orbital contribution in magnitude in most of the 29 transition-metal phases examined. The electron--hole structure explains why the orbital response can dominate over the spin response, while the linewidth dependence in Au connects the resonant contribution to magnetization injection. Across the series, the peak orbital response generally decreases with increasing $d$-shell filling, whereas the peak spin response is largest in the late $5d$ metals, where spin--orbit coupling (SOC) is strong. By contrast, the role of SOC in the orbital response is strongly material dependent. In W, a substantial coherence-driven response persists at finite linewidth even without SOC, whereas in Pt it drives large, opposing self-rotation and itinerant terms that partially cancel.

We first develop the theory (Sec.~\ref{sec:theory}) and validate its numerical implementation (Sec.~\ref{sec:num}). We then compare the spin and orbital responses (Sec.~\ref{sec:results}) and examine their physical origin (Sec.~\ref{sec:discussion}). 

\section{\label{sec:theory}Theory}

We evaluate the induced orbital magnetization as the Brillouin-zone integral of the trace of a matrix product, $M^{\rm orb}=\int{\rm Tr}[\delta\rho_{\bm k}\hat m_{\bm k}]$. The light-induced density matrix $\delta\rho_{\bm k}$ describes changes in occupations and coherences, while the orbital-moment matrix $\hat m_{\bm k}$ contains the corresponding diagonal and off-diagonal orbital-moment elements. We first construct these matrices (Secs.~\ref{sec:rho} and \ref{sec:morb}), then combine them to obtain the response (Sec.~\ref{sec:orbife}). Section~\ref{sec:itinerant} discusses the reference chemical potential, and Sec.~\ref{sec:status} states the scope of the formalism.

\subsection{The light-driven density matrix}\label{sec:rho}

We consider independent electrons driven by monochromatic light of frequency $\omega$ and intensity $I$. The field is switched on adiabatically, and we retain vertical interband transitions with a constant broadening $\eta$. For light propagating along $\hat{\bm z}$, the electric field at $z=0$ is $\bm E(t)=E_0[\hat{\bm x}\cos\omega t-\hat{\bm y}\sin\omega t]$, where $E_0=\sqrt{I/\epsilon_0c}$. We write the Hamiltonian as $H_{\bm k}+V_{\bm k}e^{i\omega t}+V^\dagger_{\bm k}e^{-i\omega t}$, with the interband coupling~\cite{Shashi2023}
\begin{align}
\label{eq:V}
V_{nm} = \frac{eE_0}{2}\,\frac{E_n-E_m}{\hbar\omega}\,\big(A^x_{nm}+iA^y_{nm}\big).
\end{align}
Here $A^\beta_{nm}=i\braket{u_n|\partial_\beta u_m}$ is the Berry connection, $\partial_\beta=\partial/\partial k_\beta$, and $e>0$ denotes the elementary charge (the electron charge is $-e$). Reversing the helicity replaces $A^x+iA^y$ by $A^x-iA^y$. For any response $M$ we denote by $M_{\rm odd}=(M_+-M_-)/2$ and $M_{\rm even}=(M_++M_-)/2$ its helicity-odd and helicity-even parts, where $M_+$ is the response to the field above and $M_-$ to the reversed helicity.

The non-oscillating second-order change in the expectation value of a one-body operator $\hat O=\sum_{ab}O_{ab}c^\dagger_ac_b$ is

\begin{align}
\label{eq:trace}
\delta\braket{\hat O} = \int\!\frac{d^3k}{(2\pi)^3}\,{\rm Tr}\left[\delta\rho_{\bm k}\,O_{\bm k}\right].
\end{align}

Here $O_{\bm k}$ is the operator matrix in the unperturbed Bloch basis and $\delta\rho_{\bm k}$ is the non-oscillating second-order correction to the density matrix. Every response is second order in the field and hence linear in $I$. For $\hat O=\hat m^{\rm spin}$, Eq.~\eqref{eq:trace} gives the spin IFE~\cite{Shashi2023}. Here $\hat{\bm m}^{\rm spin}=-(e/m_{\rm e})\hat{\bm S}$, where $\hat{\bm S}$ is the spin angular momentum and the spin $g$ factor is taken to be $2$. Both $\hat m^{\rm spin}$ and the orbital-moment matrix introduced in Sec.~\ref{sec:morb} represent magnetic moments.

Optical excitation transfers electrons from occupied states to empty states and creates coherences between Bloch states. At each $\bm k$, we label occupied states by $n,n'$ and empty states by $m,m'$. All crystals considered here are nonmagnetic and centrosymmetric, so their magnetic point group contains the combined operation ${\cal PT}$ of spatial inversion ${\cal P}$ and time reversal ${\cal T}$. Consequently, every band is at least doubly degenerate at each $\bm k$, and we refer to these pairs as ${\cal PT}$ doublets~\cite{Shashi2023}. In this labeling, $\delta\rho_{\bm k}$ has three independent blocks, where ee describes excited electrons, oo describes holes in initially occupied states, and eo describes coherences between occupied and empty states. Hermiticity fixes the remaining block, $\delta\rho^{\rm oe}=(\delta\rho^{\rm eo})^\dagger$. We use the denominator convention of Ref.~\onlinecite{Shashi2023}. Appendix~\ref{app:rho} derives the Liouville solution, whose resonant denominators are the complex conjugates of these, and shows that the two conventions give identical helicity-odd responses in the ${\cal PT}$-symmetric crystals considered here. The expressions are
\begin{align}
\delta\rho^{\rm ee}_{m'm} &= \sum_n\Big[V_{nm}V^*_{nm'}(D^-_{mn})^*D^-_{m'n}\nonumber\\
&\qquad\quad + V^*_{mn}V_{m'n}(D^+_{mn})^*D^+_{m'n}\Big],
\label{eq:rho_ee}\\
\delta\rho^{\rm oo}_{nn'} &= -\sum_m\Big[V_{nm}V^*_{n'm}(D^-_{mn})^*D^-_{mn'}\nonumber\\
&\qquad\quad + V^*_{mn}V_{mn'}(D^+_{mn})^*D^+_{mn'}\Big],
\label{eq:rho_oo}\\
\delta\rho^{\rm eo}_{mn} &= D^0_{mn}\Big\{\sum_{m'}\Big[V_{mm'}V^*_{nm'}D^-_{m'n}\nonumber\\
&\quad+V^*_{m'm}V_{m'n}D^+_{m'n}\Big]
\nonumber\\
&\quad-\sum_{n'}\Big[V^*_{n'm}V_{n'n}D^-_{mn'}+V_{mn'}V^*_{nn'}D^+_{mn'}\Big]\Big\}.
\label{eq:rho_eo}
\end{align}
Here $D^{\mp}_{mn}=(E_m-E_n\mp\hbar\omega+i\eta)^{-1}$ and $D^0_{mn}=(E_m-E_n+2i\eta)^{-1}$. The correction $\delta\rho_{\bm k}$ is traceless, expressing particle-number conservation, and transforms as $U^\dagger_{\bm k}\delta\rho_{\bm k}U_{\bm k}$ under unitary rotations within degenerate subspaces (degenerate-band gauge transformations, Sec.~\ref{sec:orbife}). This covariance follows from the transformation of the interband optical couplings $V_{nm}$.

The diagonal of Eq.~\eqref{eq:rho_ee} gives the excited-electron population, and its off-diagonal elements describe coherences between excited states. Equation~\eqref{eq:rho_oo} describes the holes in the same way, whereas the electron--hole block, Eq.~\eqref{eq:rho_eo}, contains only one resonant denominator, $D^\mp$, paired with the nonresonant factor $D^0_{mn}$. These terms therefore lack the doubly resonant population structure. For regular resonant manifolds, their integrated contribution remains finite as $\eta\to0$, unlike the $1/\eta$ growth of the populations (Appendix~\ref{app:rho}). We call coherences between states of the same degenerate subspace intra-group and those between different subspaces inter-group. The off-diagonal elements of the ee and oo blocks must be retained for two related but distinct reasons. Within an exactly degenerate subspace, the populations of individual states depend on the choice of basis, and only the full block is gauge covariant~\cite{Shashi2023}. Between nearly degenerate states, $|E_m-E_{m'}|\lesssim\eta$, they are not required by covariance but can contribute appreciably to the response.

\subsection{Orbital-moment matrix}\label{sec:morb}

We construct a $\bm k$-local orbital-moment matrix that couples to the populations and coherences of $\delta\rho_{\bm k}$ and transforms covariantly within degenerate subspaces. Its scope and relation to the current-defined magnetization are discussed in Sec.~\ref{sec:status}.

An ordinary $\bm k$ derivative acts on both the Bloch states and any $\bm k$-dependent rotation within their degenerate subspace. To remove the latter, let $G(n)$ denote the degenerate subspace containing band $n$ at $\bm k$, and define the covariant derivative
\begin{align}
\ket{D_\beta u_n} \equiv \sum_{l\notin G(n)}\ket{u_l}\braket{u_l|\partial_\beta u_n} = -i\sum_{l\notin G(n)}\ket{u_l}A^\beta_{ln}.
\end{align}
Projecting out the connection within $G(n)$ ensures that the covariant derivative transforms in the same way as the Bloch states under unitary rotations within that subspace. We then define
\begin{align}
\label{eq:mhat}
\hat m^\alpha_{nm}(\mu) &\equiv -\frac{ie}{2\hbar}\,\epsilon_{\beta\gamma\alpha}
\Big\langle D_\beta u_n\Big|H_{\bm k}+\Ebar_{nm}-2\mu\Big|D_\gamma u_m\Big\rangle
\nonumber\\
&= -\frac{ie}{2\hbar}\,\epsilon_{\beta\gamma\alpha}\!\!\sum_{l\notin G(n)\cup G(m)}\!\! A^\beta_{nl}\big[E_l+\Ebar_{nm}-2\mu\big]A^\gamma_{lm}.
\end{align}
Here, $\Ebar_{nm}=\frac12(E_n+E_m)$ is the symmetric energy weight that ensures Hermiticity. Separating the weight as $[E_l-\Ebar_{nm}]+2[\Ebar_{nm}-\mu]$ gives
\begin{align}
\label{eq:split}
\hat m^\alpha_{nm}(\mu) = m^{{\rm self},\alpha}_{nm}+\frac{e}{\hbar}\big(\mu-\Ebar_{nm}\big)\,\Omega^\alpha_{nm},
\end{align}
with the self-rotation and Berry-curvature matrices
\begin{align}
\label{eq:selfcurv}
m^{{\rm self},\alpha}_{nm}&=-\frac{ie}{2\hbar}\,\epsilon_{\beta\gamma\alpha}\!\!\sum_{l\notin G(n)\cup G(m)}\!\!A^\beta_{nl}\big[E_l-\Ebar_{nm}\big]A^\gamma_{lm},\nonumber\\
\Omega^\alpha_{nm}&=i\,\epsilon_{\beta\gamma\alpha}\!\!\sum_{l\notin G(n)\cup G(m)}\!\!A^\beta_{nl}A^\gamma_{lm},
\end{align}
where the restriction on $l$ follows from the projected derivatives in Eq.~\eqref{eq:mhat}. For a nondegenerate band, $\Omega_{nn}$ is the Berry curvature; within a degenerate subspace, it is a diagonal element of the non-Abelian curvature matrix. The diagonal self-rotation element is $m^{\rm self}_{nn}=\frac{e}{2\hbar}{\rm Im}\braket{\partial u_n|\times(H-E_n)|\partial u_n}$, the orbital moment of a Bloch wave packet~\cite{Xiao2010}. The diagonal of Eq.~\eqref{eq:split} therefore reproduces the zero-temperature integrand of the modern theory of orbital magnetization~\cite{Ceresoli_2006,Shi_2007}.

For states in different degenerate subspaces, $m^{\rm self}_{nm}$ is obtained from the $\bm k$-local part of the symmetrized orbital magnetic-moment operator, $-\frac{e}{4}(\bm r\times\bm v-\bm v\times\bm r)$, using the interband position matrix elements $r^\beta_{nl}=A^\beta_{nl}$. It is the symmetrized interband orbital-moment matrix of the non-Abelian wave-packet theory~\cite{Culcer2005}, which is used in modern-theory treatments of the orbital Hall effect~\cite{Bhowal2021,Cysne2022,Pezo2022}. The center-of-mass part of $\bm r\times\bm v$ is not $\bm k$-local. In the modern theory it gives the itinerant term. Equation~\eqref{eq:split} extends this itinerant moment to inter-group coherences through the symmetric energy weight $\mu-\Ebar_{nm}$.

The decomposition in Eq.~\eqref{eq:split} separates the intrinsic moment of a Bloch wave packet from the energy-weighted Berry curvature. It should not be identified term by term with the local- and itinerant-circulation decomposition of the equilibrium Wannier formulation~\cite{Ceresoli_2006,Lopez2012,Ahuja2026}. Both parts of Eq.~\eqref{eq:split} are separately invariant under a common shift of the band energies and $\mu$, unlike the individual local- and itinerant-circulation terms when $\int{\rm Tr}[\rho\,\Omega]\neq0$, as can occur in a ferromagnet or a driven state. Throughout this work, the self-rotation and the itinerant contribution denote the two terms of Eq.~\eqref{eq:split}.

The weight $(\mu-E)$ of the itinerant term has a direct semiclassical meaning. In a magnetic field, the phase-space density of states of band $n$ becomes ${\cal D}_n=1+\frac{e}{\hbar}\bm B\cdot\bm\Omega_n$ and the wave-packet energy becomes $E_n-\bm m^{\rm self}_n\cdot\bm B$~\cite{Xiao_2005}. For prescribed occupations $f_n(\bm k)$, the electronic energy measured relative to a reservoir at chemical potential $\mu$ is $\sum_n\int f_n{\cal D}_n(E_n-\bm m^{\rm self}_n\cdot\bm B-\mu)$, and its derivative with respect to $\bm B$ at fixed $f_n(\bm k)$ is
\begin{align}
\label{eq:semicl}
-\frac{\partial}{\partial\bm B}\big\langle H-\mu N\big\rangle &= \sum_n\int\!\frac{d^3k}{(2\pi)^3}\,f_n\,\hat{\bm m}_{nn}(\mu),\nonumber\\
\hat{\bm m}_{nn}(\mu)&=\bm m^{\rm self}_n+\frac{e}{\hbar}(\mu-E_n)\bm\Omega_n,
\end{align}
which is the diagonal of Eq.~\eqref{eq:split}. This derivative does not require thermal occupations, but it assumes a reservoir at chemical potential $\mu$. At fixed $f_n(\bm k)$, the magnetic field changes the phase-space density of states and hence the particle number. The term $-\mu N$ accounts for the associated exchange with the reservoir.

In equilibrium, by contrast, the magnetization follows from the grand potential, whose entropy term, added to $(\mu-E_n)f_n$, gives $k_BT\ln[1+e^{-(E_n-\mu)/k_BT}]$, the finite-temperature expression of the modern theory~\cite{Shi_2007,Xiao2010}. At zero temperature, the two weights coincide. For a general coherently driven state, the equilibrium grand-potential argument does not supply this thermal weighting, and the energy derivative is not necessarily the magnetization generated by the circulating currents. Equation~\eqref{eq:semicl} therefore provides a physically motivated, rather than derived, assignment of the diagonal orbital moment for the driven state.

Our construction is closely related to the gauge-covariant orbital-angular-momentum operator of Sastges {\it et al.}~\cite{Sastges2026}. The difference lies in the covariant derivative. Those formulations remove connections between states within the occupied manifold and within the unoccupied manifold. Our construction removes only connections within each degenerate subspace, retaining the diagonal wave-packet moment of Eq.~\eqref{eq:semicl}. Because this projection depends on the band structure rather than the occupations, its definition remains unchanged when the occupations are driven out of equilibrium. The two constructions give the same total ground-state magnetization, because the contributions connecting pairs of occupied bands cancel when summed over the filled manifold. They nevertheless divide this total differently between the self-rotation and itinerant parts, because the cancellation holds for the total moment but not for the two parts separately.

Optical excitation, however, changes the occupations of individual bands. Our construction retains the connections to other occupied bands for holes and to other empty bands for excited electrons. The manifold projection removes these connections, so the two constructions assign different moments to the photoexcited carriers.

\subsection{Orbital IFE}\label{sec:orbife}

We evaluate the $\bm k$-local interband contribution obtained by contracting the light-induced density matrix with the orbital-moment matrix,
\begin{align}
\label{eq:orb}
M^{\rm orb}_\alpha &\equiv \int\!\frac{d^3k}{(2\pi)^3}\,{\rm Tr}\big[\delta\rho_{\bm k}\,\hat m^\alpha_{\bm k}(\mu)\big]\nonumber\\
&= \int\!\frac{d^3k}{(2\pi)^3}\Big\{
{\rm Tr}\big[\delta\rho^{\rm ee}\hat m^{\rm ee}\big]
+{\rm Tr}\big[\delta\rho^{\rm oo}\hat m^{\rm oo}\big]\nonumber\\
&\qquad+2{\rm Re}\,{\rm Tr}\big[\delta\rho^{\rm eo}\hat m^{\rm oe}\big]\Big\}.
\end{align}
The first two traces give the excited-electron and hole contributions, respectively; the latter includes the depletion of initially occupied states. The third term describes the electron--hole coherences. Throughout this work, $M^{\rm orb}$ denotes the quantity defined by Eq.~\eqref{eq:orb}. Possible additional contributions from spatial nonlocality, optical dressing of the moment matrix and intraband dynamics are discussed in Sec.~\ref{sec:status}.

The eigenstates of $H_{\bm k}$ are not unique. Within each degenerate subspace, they can be replaced, at each $\bm k$, by any unitary combination,
\begin{align}
\label{eq:gauge}
u_n\longrightarrow\sum_{n'\in G(n)}u_{n'}\,U^{G}_{n'n}(\bm k).
\end{align}

The unitary matrices $U^G(\bm k)$ may vary independently at each $\bm k$; for a nondegenerate state, the transformation reduces to a phase change. We refer to Eq.~\eqref{eq:gauge} as a degenerate-band gauge transformation~\cite{Shashi2023}. For states in different degenerate groups, $A^\beta_{nm}=i\braket{u_n|\partial_\beta H_{\bm k}|u_m}/(E_m-E_n)$ contains no derivative of the gauge rotation and transforms covariantly as $A\to U^\dagger AU$, where $U=\bigoplus_GU^G$. The optical coupling $V$, the density matrix $\delta\rho_{\bm k}$, the curvature $\Omega$ and the orbital-moment matrices $m^{\rm self}$ and $\hat m$ transform in the same way. Each term of Eq.~\eqref{eq:orb} is the trace of a product of such matrices and is therefore gauge invariant at every $\bm k$.

Equation~\eqref{eq:gauge} mixes only states of equal energy. Rotations between states of different energies require transforming the Hamiltonian and response equations consistently. Because the inputs are the energies and velocity matrix elements of $H_{\bm k}$, the result is independent of any smooth gauge used to compute them, such as the Wannier gauge, apart from the interpolation error and the truncation of the sum over $l$ to the Wannier manifold. The external terms that correct the truncation (Sec.~\ref{sec:wannier}) are built with the same projection and transform in the same way. For simplicity, the numerical gauge test in Sec.~\ref{sec:tests} is performed without them.

For a change of occupations alone, $\delta\rho_{nm}=\delta f_n\delta_{nm}$, the integrand of Eq.~\eqref{eq:orb} reduces to $\sum_n\delta f_n[m^{\rm self}_n+\frac{e}{\hbar}(\mu-E_n)\Omega_n]$, the change of Eq.~\eqref{eq:semicl} at fixed $\mu$. Summed over the occupied states at $\mu=E_{\rm F}$, the same diagonal elements give the ground-state orbital magnetization (Appendix~\ref{app:equil}), used as a numerical check in Sec.~\ref{sec:tests}.

For a chosen component $\alpha$, we diagonalize $\hat m^\alpha$ within each degenerate subspace. Retaining the diagonal populations, the doubly resonant part becomes
\begin{align}
\label{eq:orb_dr}
M^{\rm orb}_{\rm dr} = \int\!\frac{d^3k}{(2\pi)^3}\sum_n^{\rm occ}\sum_m^{\rm emp}
\frac{|V_{nm}|^2\big[\hat m_{mm}(\mu)-\hat m_{nn}(\mu)\big]}{(E_m-E_n-\hbar\omega)^2+\eta^2},
\end{align}
the orbital counterpart of the spin expression of Ref.~\onlinecite{Shashi2023}. Each optical transition removes an electron from an occupied state $n$ and places it in an empty state $m$. The orbital moment changes by $\Delta m=m_e-m_v$, with $m_e=\hat m_{mm}$ and $m_v=\hat m_{nn}$, and Eq.~\eqref{eq:orb_dr} weights this moment change by the optical matrix element and the resonant denominator. Removing an electron with moment $m_v$ leaves a hole with moment $m_h\equiv-m_v$. The pair therefore carries $\Delta m=m_e+m_h$. We use this hole convention throughout, so the occupied-block contribution of Eq.~\eqref{eq:orb} already includes the depletion sign.\footnote{In our earlier spin-IFE theory~\cite{Shashi2023}, the hole term $M^{\rm IFE}_{\rm hole}$ was defined with the moment of the depleted states and entered as $M^{\rm IFE}_{\rm elec}-M^{\rm IFE}_{\rm hole}$, so it corresponds to minus the hole contribution defined here.}  The itinerant weight $(\mu-E)$ is negative for the empty state and positive for the occupied one. For Berry curvature of the same sign, the itinerant parts of $m_e$ and $m_v$ therefore have opposite signs, and the electron and hole moments add.

For a resonant transition, $E_m-E_n=\hbar\omega$, the itinerant term of Eq.~\eqref{eq:split} gives the moment change per electron--hole pair
\begin{align}
\label{eq:pair}
\Delta\hat m^{\rm itin}_{nm}&\equiv\frac{e}{\hbar}\big[(\mu-E_m)\Omega_m-(\mu-E_n)\Omega_n\big]\nonumber\\
&= -e\omega\,\bar\Omega+\frac{e}{\hbar}(\mu-\Ebar_{nm})(\Omega_m-\Omega_n),
\end{align}
with $\bar\Omega=\frac12(\Omega_m+\Omega_n)$. The first term, $-e\omega\bar\Omega$, is independent of $\mu$ and can remain nonzero even when $\Omega_m=\Omega_n$, because the energy weights of the excited and depleted states differ by $\hbar\omega$. Equal Berry curvatures therefore need not produce cancelling electron and hole moments. The second term depends on the curvature difference and can be comparable to the first, as illustrated for Au in Sec.~\ref{sec:au}.

Equation~\eqref{eq:orb_dr} makes the electron--hole interpretation explicit, but numerical calculations require the full matrix expression. First-principles codes generally return states in an arbitrary basis within each degenerate subspace, rather than one that diagonalizes the chosen moment component. Moreover, Eq.~\eqref{eq:orb_dr} omits the interband coherences, including the electron--hole terms of Eq.~\eqref{eq:rho_eo}. We therefore evaluate the full traces in Eq.~\eqref{eq:orb}, retaining both intra-group and inter-group coherences.

Gauge covariance and the equilibrium limit do not uniquely determine the orbital moment matrix elements between states of different energies. While the inter-group self-rotation contribution follows directly from the symmetrized orbital magnetic-moment operator, the remaining ambiguity lies in the energy weight of the itinerant extension. Choosing the symmetric average $\Ebar_{nm}$ preserves Hermiticity, whereas replacing it by $E_n$ or $E_m$ separately does not. We examine the sensitivity of our results to alternative Hermitian energy weights in Sec.~\ref{sec:trends}.

Inter-group matrix elements enter Eq.~\eqref{eq:orb} only through coherences between states of different energies. For regular resonant manifolds with fixed nonzero inter-group splittings, the integrated contribution remains finite as $\eta\to0$, whereas the population term scales as $1/\eta$. Consequently, the leading clean-limit coefficient depends only on the diagonal and intra-group blocks, as verified for Au in Sec.~\ref{sec:injection}.

At finite linewidth, however, the inter-group contributions can become appreciable, particularly when band splittings are comparable to $\eta$. In Au at $\eta=0.1$~eV, for example, the entire inter-group block contributes about 10\% of the total response (Sec.~\ref{sec:tests}). In W, by contrast, omitting SOC quenches the band-diagonal moments, leaving inter-group coherences to carry the calculated response (Sec.~\ref{sec:trends}).

\subsection{The chemical-potential term}\label{sec:itinerant}

Only the itinerant Berry-curvature term in Eq.~\eqref{eq:split} depends on the reference chemical potential. The part of Eq.~\eqref{eq:orb} proportional to $\mu$ is
\begin{align}
\label{eq:muterm}
\frac{e}{\hbar}\,\mu\int\!\frac{d^3k}{(2\pi)^3}{\rm Tr}\big[\delta\rho_{\bm k}\Omega^z_{\bm k}\big] = -\frac{\mu}{e}\,\delta\sigma^{\Omega}_{xy},
\end{align}
where $\delta\sigma^{\Omega}_{xy}\equiv-\frac{e^2}{\hbar}\int\frac{d^3k}{(2\pi)^3}{\rm Tr}[\delta\rho_{\bm k}\Omega^z_{\bm k}]$ is a curvature-weighted response of the driven state, for light along $\hat{\bm z}$. Particle-number conservation, ${\rm Tr}\,\delta\rho=0$, does not require the curvature-weighted trace ${\rm Tr}[\delta\rho\,\Omega^z]$ to vanish. For diagonal populations, a nonzero value arises when the excited and depleted states have different Berry curvatures.

For diagonal occupation changes, $\delta\sigma^{\Omega}_{xy}$ is the corresponding change in the intrinsic anomalous Hall conductivity, $\sigma_{xy}=-\frac{e^2}{\hbar}\int f\,\Omega$ with $J_x=\sigma_{xy}E_y$~\cite{Xiao2010}. More generally, restricting the density matrix to populations and intra-group coherences gives the clean-probe dc interband Hall response derived in Ref.~\onlinecite{companionPRL}. This identification does not extend to the full inter-group coherence contribution retained in Eq.~\eqref{eq:muterm}.

Three operations involving $\mu$ must be distinguished. First, shifting the energy zero of all $E_n$ together with $\mu$ leaves Eq.~\eqref{eq:orb} unchanged. Second, changing the actual Fermi level alters the equilibrium occupations and optical transitions, and hence $\delta\rho_{\bm k}$ itself. Finally, the derivative $dM^{\rm orb}/d\mu$ represents a third operation in which the reservoir reference is varied while the band structure and the density matrix are held fixed.

Choosing the reference requires an additional assumption, because a general nonthermal population does not define a unique thermodynamic chemical potential. In equilibrium, the $\mu$ dependence of the orbital magnetization is associated with boundary currents, which depend on the occupation of states near the sample edge, set by $E_{\rm F}$. In the driven state, the corresponding boundary contribution would depend on how the excited region exchanges particles with its surroundings. For a locally illuminated sample, the excited region borders unilluminated metal rather than a physical sample edge. We assume that this surrounding metal acts as a particle reservoir at $E_{\rm F}$.

An equilibrium boundary-sensitivity result~\cite{Moseni2024} suggests, by analogy, a characteristic length $\ell\sim\hbar v_{\rm F}/\eta$ beyond which the bulk response should not depend on the boundary (Appendix~\ref{app:meso}). For the linewidths considered here, $\ell$ ranges from a few nanometers to about $100$~nm, well below a typical illuminated-spot size. This heuristic does not establish equilibration with the surrounding metal. We adopt $\mu=E_{\rm F}$ and report $dM^{\rm orb}/d\mu$ to quantify sensitivity to the value of the reference. This sensitivity is evaluated within the formalism and does not measure the uncertainty of the reservoir premise itself (Sec.~\ref{sec:status}).

\subsection{Scope of the driven-state formalism}\label{sec:status}

Here, we combine the second-order Liouville response with a covariant orbital-moment matrix that recovers the zero-temperature equilibrium magnetization. These properties do not by themselves establish Eq.~\eqref{eq:orb} as the complete current-defined magnetization of the driven state.

Three elements of the construction are not established by these properties. First, the extension of the itinerant energy weight to the driven state assumes that the surrounding unilluminated metal supplies the reservoir reference $\mu=E_{\rm F}$. Its equivalence to the magnetization obtained from the induced current has not been established. Second, covariance and the equilibrium limit do not uniquely fix the energy weight of the itinerant matrix elements between different degenerate subspaces. These elements contribute only through coherences and, within the evaluated model, drop out of the leading clean-limit term when $\eta$ is below the splittings of the bands involved (Secs.~\ref{sec:orbife} and \ref{sec:injection}). Third, the calculation uses the interband coupling of Eq.~\eqref{eq:V} and omits optical dressing of the moment matrix, spatially nonlocal contributions and intraband dynamics.

Optical dressing can modify the moment matrix because it depends on the geometry of the Bloch states. In the static case, this dependence produces a correction to the orbital Hall conductivity beyond the Kubo contribution~\cite{Sastges2026}. The optical analog enters at second order through $\delta^{(2)}\hat m$ or through the product of the first-order changes of $\hat m$ and $\rho$. Their linewidth scaling has not been established, so they cannot yet be excluded from the leading clean-limit response. The injection rate of Sec.~\ref{sec:injection} therefore refers to the evaluated interband contribution, whose $1/\eta$ coefficient depends only on the density matrix, the diagonal and intra-group moment blocks, and the reference $\mu$. We use the spin and orbital moment matrices defined above; a consistent relativistic transformation of these observables, including the corrections discussed in Ref.~\onlinecite{Ado2026}, is beyond the present treatment.

\section{\label{sec:num}Computational method and validation}

\begin{figure*}[!t]
\centering
\includegraphics[width=\textwidth]{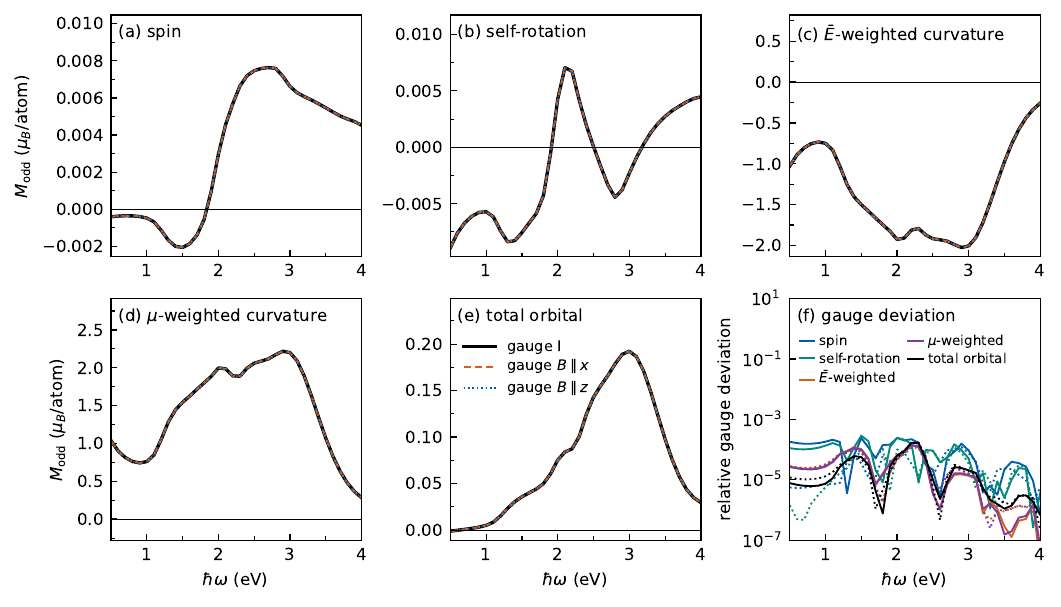}
\caption{\label{fig:gauge} Gauge test for Au using independently generated data sets: atomic-like starting wave functions (I, solid) and weak Zeeman fields along $x$ (dashed) and $z$ (dotted). (a) Spin response; (b) self-rotation; (c) energy-weighted curvature term $-\frac{e}{\hbar}\Ebar\,\Omega$; (d) reference-weighted term $\frac{e}{\hbar}\mu\,\Omega$; and (e) total orbital response. The curves are visually indistinguishable, demonstrating numerical reproducibility consistent with the analytical gauge covariance.
(f) Deviations from set I, $|M^{B}-M^{\rm I}|/\max_\omega|M^{\rm I}|$, for fields along $x$ (solid) and $z$ (dotted), normalized separately for each quantity.}
\end{figure*}

We first describe the electronic-structure calculations and Wannier interpolation, then test three requirements for reliable results, namely gauge invariance, preservation of degenerate subspaces, and convergence of the Brillouin-zone integration. Because these conditions are distinct, satisfying one does not guarantee the others.

\subsection{Electronic structure and Wannier interpolation}\label{sec:wannier}

Density-functional calculations were performed with Quantum {\small ESPRESSO}~\cite{Giannozzi2017} in the generalized-gradient approximation~\cite{Perdew_1996}, with fully relativistic optimized norm-conserving pseudopotentials~\cite{Hamann2013} from the PseudoDojo library~\cite{VANSETTEN201839}. We used a plane-wave cutoff of $120$~Ry and experimental lattice parameters, as in Ref.~\onlinecite{Mishra2025}. The self-consistent calculations used $24^3$ $k$-meshes for the bcc and fcc metals and $16^3$ for the hcp metals. Maximally localized Wannier functions~\cite{Marzari2012} of $s$, $p$ and $d$ character, eighteen spinor functions per atom, were constructed with Wannier90~\cite{Pizzi2020} from an $8^3$ $k$-mesh, with element-specific disentanglement windows as described in Sec.~\ref{sec:wanquality}.

Within the Wannier manifold, Eqs.~\eqref{eq:rho_ee}--\eqref{eq:orb} are evaluated from the band energies and the full Berry-connection matrix $\bm A_{nm}(\bm k)$, both available from Wannier interpolation~\cite{Wang2006,Stepan2021}. We write $\bm A=\bar{\bm A}+i\bm D$, with $\bar{\bm A}$ the interpolated Wannier position matrix and $\bm D$ the internal term built from the Hamiltonian derivative~\cite{Lopez2012}, so that $\hat m$ is the sum-over-states orbital moment restricted to the Wannier manifold. Spin and orbital responses share the same $\delta\rho_{\bm k}$ and are computed together.

Contributions from states outside the Wannier manifold are included through the external matrices $\braket{\partial_\beta u|H_{\bm k}|\partial_\gamma u}$ of the ground-state theory~\cite{Lopez2012}, using the same covariant projection outside $G(n)\cup G(m)$. These terms are included in the transition-metal survey except for Co; implementation and validation details are given in Sec.~III of the Supplemental Material (SM)~\cite{SM}. They are omitted from the gauge test, the $k$-mesh tests (Fig.~S1~\cite{SM}), and the detailed Au analyses (Figs.~\ref{fig:au} and \ref{fig:eta}).

Unless stated otherwise, the light is circularly polarized and propagates along $\hat z$, the $[001]$ axis of the cubic and the $[0001]$ axis of the hcp crystals, with $\eta=0.1$~eV and $\mu=E_{\rm F}$. Induced moments are given per atom, obtained by multiplying the magnetization densities by $V_{\rm cell}/N_{\rm at}$, at a reference intensity $I_0=10^{16}$~W/m$^2$. Because the response scales linearly as $I/I_0$ within the perturbative regime, $I_0$ serves solely as a normalization scale, and extrapolation to this value need not remain perturbative for every material and photon energy. The peak response denotes the maximum magnitude over $1.5$--$3.5$~eV.

We group states into degenerate subspaces using an energy tolerance $\Delta=10^{-3}$~eV for all nonmagnetic metals, chosen to accommodate small artificial splittings of the ${\cal PT}$ doublets. In the Zeeman-field test sets of Sec.~\ref{sec:tests}, the doublet splittings are $2.0$--$2.4\times10^{-4}$~eV. Convergence tests are given in Sec.~II of the SM~\cite{SM}.

\subsection{Gauge invariance, equilibrium limit and inter-group coherences}\label{sec:tests}

We verify the gauge invariance of our formulation in two ways. First, random unitary rotations within degenerate subspaces of dimension one to three leave every contribution to Eq.~\eqref{eq:orb} invariant, as required by Eq.~\eqref{eq:gauge}. Second, we compare three independently generated DFT data sets for Au, constructed following Ref.~\onlinecite{Shashi2023}: one initialized from atomic-like wave functions and two generated using weak Zeeman fields along $x$ and $z$ (Fig.~\ref{fig:gauge}). Across these three gauges, the orbital responses agree to within $3\times10^{-4}$ of their respective peaks, matching the $2.4\times10^{-4}$ spread of the spin response. This consistency confirms numerical reproducibility across independently chosen gauges, in line with our analytical covariance. By contrast, the perturbed-wavefunction expression varies across the same data sets, reflecting its inherent gauge dependence (Appendix~\ref{app:why}).

Next, we benchmark the equilibrium limit of Eq.~\eqref{eq:orb}. Because the equilibrium orbital magnetization vanishes by time-reversal symmetry in the nonmagnetic metals studied here, we perform this check on ferromagnetic bcc Fe. Summing the diagonal blocks of $\hat m$ over the occupied states on a $30^3$ $\bm k$-grid yields $0.02785\,\mu_B$ per atom, agreeing with WannierBerri~\cite{Stepan2021} for the same Wannier set. Including the external terms raises this value to $0.073\,\mu_B$ per atom~\cite{magnetic_paper}, which compares well with the $0.086\,\mu_B$ orbital moment measured by x-ray magnetic circular dichroism~\cite{Chen1995}.

Finally, we assess the sensitivity to the inter-group block of $\hat m$, which contains the only element of the orbital-moment matrix not uniquely fixed by the formalism, the energy weight of its itinerant part (Sec.~\ref{sec:status}), and enters Eq.~\eqref{eq:orb} exclusively through inter-group coherences. Setting this block to zero alters the orbital IFE in Au by $7\%$ at $2.5$~eV and by at most $12\%$ of the spectral peak across the $1.5$--$3.5$~eV range. Populations and intra-group coherences therefore dominate the response in Au.

\subsection{Wannier quality and Brillouin-zone convergence}
\label{sec:wanquality}

Reliable orbital-IFE calculations require Wannier interpolation to preserve the degenerate Bloch subspaces. A small Wannier spread alone does not guarantee this, and artificial splitting of the ${\cal PT}$ doublets introduces sensitivity to the degeneracy tolerance $\Delta$. In all phases considered here, a mirror plane containing the light axis reverses both the helicity and $M_z$, so the helicity-even response must vanish. Its residual, $|M_{\rm even}|/|M_{\rm odd}|$, is therefore a useful diagnostic of the Wannier representation, and for each element we selected the disentanglement windows that minimize it. The selected windows, symmetry diagnostics, and sensitivity to the Wannier representation are reported in Sec.~I of the SM~\cite{SM}.

We assess Brillouin-zone convergence by the largest change of the orbital spectrum between successive $k$-meshes over $1.5$--$3.5$~eV, normalized to the peak response of the initial mesh over $0.5$--$5$~eV (Sec.~II of the SM~\cite{SM}). All metals except Ti and Zn reach final changes below $5\%$ by this measure. The criterion measures spectral changes relative to the peak rather than pointwise accuracy; checks of individual quantities quoted in the text are given in the SM. Ti and Zn remain unconverged even at $360^3$, owing to sharp curvature near nearly degenerate bands on the hexagonal zone face; their tabulated values are therefore estimates (Fig.~S1 and Table~S2~\cite{SM}).

\begin{figure}[!t]
\centering
\includegraphics[width=\columnwidth]{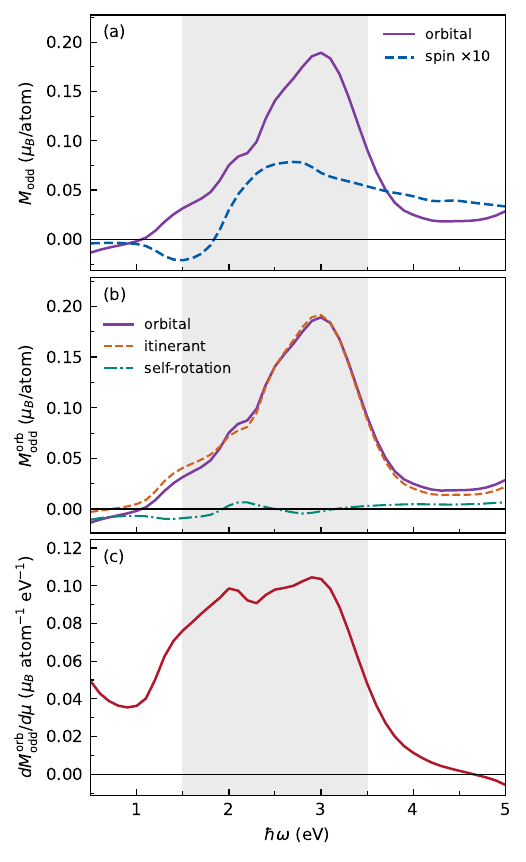}
\caption{\label{fig:au} Helicity-odd spin and orbital IFE of Au.
(a) Orbital and spin responses, with the spin response multiplied by ten. (b) Self-rotation and itinerant contributions. (c) Reference sensitivity $dM^{\rm orb}_{\rm odd}/d\mu$ at fixed driven density matrix. }
\end{figure}

\begin{table*}[!t]
\caption{\label{tab:tm} Helicity-odd spin and orbital moments of 29 phases treated as nonmagnetic, in $10^{-3}\,\mu_B$ per atom. The final two columns give the self-rotation and reference sensitivity at $2.5$~eV; the latter is in $10^{-3}\,\mu_B$ per atom per eV. Values at $1.55$~eV are interpolated. External Wannier terms are included except for Co ($^{\ddagger}$). $^{\dagger}$Unconverged estimates; the sign of Zn at $2.5$~eV remains unresolved. Wannier-representation diagnostics are provided in Table~S1~\cite{SM}. Fe, Co, Ni, and Cr are hypothetical nonmagnetic phases; Mn and Hg use bcc and hcp structures, respectively.}
\begin{ruledtabular}
\begin{tabular}{llrrrrrrrr}
    & & \multicolumn{2}{c}{1.55 eV} & \multicolumn{2}{c}{2.5 eV} & \multicolumn{2}{c}{3.1 eV} & & \\
    & & spin & orb & spin & orb & spin & orb & orb self & $dM/d\mu$ \\
\hline
V & bcc & 0.03 & $-$103.4 & 0.10 & $-$247.3 & 0.05 & $-$216.6 & 31.5 & 91 \\
Cr & bcc & 0.08 & 39.0 & 0.17 & $-$310.5 & 0.04 & $-$486.3 & 28.8 & 117 \\
Mn & bcc & 0.22 & 40.2 & 0.24 & $-$243.3 & 0.03 & $-$224.3 & 32.3 & 139 \\
Fe & bcc & $-$0.30 & $-$20.5 & $-$0.31 & $-$191.5 & $-$0.27 & $-$85.7 & $-$7.9 & $-$34 \\
Nb & bcc & 0.02 & $-$111.2 & 0.17 & 223.0 & 0.33 & $-$125.3 & 8.5 & $-$16 \\
Mo & bcc & 0.60 & 465.5 & 0.53 & $-$29.6 & 0.56 & $-$289.9 & 14.2 & $-$147 \\
Ta & bcc & $-$1.32 & $-$97.6 & 0.20 & $-$6.8 & 0.33 & 87.7 & $-$8.5 & 162 \\
W & bcc & 5.17 & 262.6 & 2.16 & 48.9 & 2.84 & 101.5 & $-$97.9 & 126 \\
Ni & fcc & 0.56 & $-$22.3 & 0.26 & $-$15.8 & 0.30 & $-$4.2 & $-$3.1 & 37 \\
Cu & fcc & $-$0.37 & 4.0 & $-$0.30 & 59.7 & 0.03 & 66.4 & $-$7.0 & 48 \\
Rh & fcc & 2.71 & $-$32.2 & $-$1.15 & $-$188.2 & $-$0.26 & $-$89.3 & $-$2.3 & $-$55 \\
Pd & fcc & 3.15 & 22.4 & 1.87 & $-$48.5 & 1.59 & 3.9 & $-$13.6 & 7 \\
Ag & fcc & $-$0.02 & $-$12.2 & $-$0.08 & $-$6.0 & $-$1.08 & 21.5 & $-$5.2 & 5 \\
Ir & fcc & 29.59 & $-$22.5 & 5.55 & $-$42.9 & $-$6.47 & $-$114.5 & 94.8 & 188 \\
Pt & fcc & 26.29 & $-$52.2 & 2.39 & $-$8.4 & 1.72 & $-$13.9 & 57.2 & 117 \\
Au & fcc & $-$2.01 & 31.9 & 7.63 & 145.4 & 6.37 & 183.9 & 6.6 & 98 \\
Sc & hcp & 0.11 & $-$632.3 & 0.00 & 75.8 & $-$0.01 & 38.7 & 16.1 & $-$104 \\
Ti$^{\dagger}$ & hcp & 0.00 & 302.9 & 0.03 & 8.2 & 0.00 & $-$143.9 & 4.7 & 262 \\
Co$^{\ddagger}$ & hcp & $-$0.91 & $-$81.9 & $-$0.14 & $-$32.1 & $-$0.01 & $-$162.8 & $-$0.6 & $-$18 \\
Zn$^{\dagger}$ & hcp & 0.03 & $-$33.4 & 0.02 & 31.6 & 0.01 & 6.1 & 2.6 & 30 \\
Y & hcp & 0.84 & 142.2 & 0.20 & 2.7 & 0.01 & 24.3 & 21.0 & 131 \\
Zr & hcp & $-$0.56 & 214.2 & $-$0.56 & 125.9 & 0.15 & $-$114.4 & 25.8 & 474 \\
Tc & hcp & 2.09 & $-$194.1 & $-$1.25 & 545.0 & 0.25 & 89.3 & 13.1 & $-$86 \\
Ru & hcp & $-$1.30 & $-$702.4 & $-$1.23 & 472.7 & 0.93 & $-$254.4 & $-$73.6 & 179 \\
Cd & hcp & 0.49 & $-$26.7 & 0.24 & $-$96.4 & 0.18 & $-$50.5 & 2.9 & 61 \\
Hf & hcp & 8.11 & 439.8 & $-$0.76 & 540.6 & 0.83 & 24.8 & $-$72.9 & 399 \\
Re & hcp & 9.08 & $-$140.5 & $-$2.49 & $-$10.8 & $-$17.04 & 258.0 & $-$43.8 & $-$116 \\
Os & hcp & $-$2.29 & $-$32.5 & $-$6.71 & $-$377.5 & $-$26.13 & $-$282.5 & 75.9 & 348 \\
Hg & hcp & $-$0.68 & 29.1 & $-$0.03 & $-$6.3 & 0.13 & $-$41.0 & 8.1 & 19 \\
\end{tabular}
\end{ruledtabular}
\end{table*}

\section{\label{sec:results}Results}

\subsection{Bulk Au}\label{sec:au}

We first examine the orbital IFE of Au as shown in Fig.~\ref{fig:au}. Unless otherwise stated, numerical values in this subsection refer to a photon energy of $2.5$~eV. All Au results in this subsection and in Secs.~\ref{sec:large} and \ref{sec:injection} were calculated without external Wannier terms. The external terms change the Au orbital total by $3\%$ (Table~S4~\cite{SM}), and the fully corrected values are listed in Table~\ref{tab:tm}.

Above the $d$--$s$ absorption onset, the orbital response of Au is more than an order of magnitude larger than the spin response [Fig.~\ref{fig:au}(a)]. The orbital moment remains positive from about $1.1$ to $5$~eV and peaks near $3$~eV, whereas the spin moment changes sign near $1.9$~eV. With the external terms included (Table~\ref{tab:tm}), the orbital-to-spin ratio is $19$ at $2.5$~eV and $29$ at $3.1$~eV. Earlier semiclassical treatments also predicted a dominant orbital response in metals~\cite{HERTEL2006L1,Hurst2018}, but through intraband currents rather than the interband mechanism considered here (Sec.~\ref{sec:limits}). The decomposition below identifies which part of the orbital moment produces this dominance.

The itinerant term carries most of the orbital response [Fig.~\ref{fig:au}(b)]. The self-rotation is nearly zero, about $5\%$ of the total with the external terms included. Only the itinerant total is meaningful here: its energy-weighted and $\mu$-weighted curvature terms, shown separately in Fig.~\ref{fig:gauge}(c,d), each depend on the choice of energy zero, whereas their sum does not.

The electron and hole contributions ($0.021$ and $0.128\,\mu_B$ per atom, respectively) share the same sign and thus reinforce rather than cancel, whereas the electron--hole coherences contribute only $-0.008\,\mu_B$ per atom. Within the pair-moment decomposition of Eq.~\eqref{eq:pair}, the $\mu$-independent and curvature-difference terms are comparable in magnitude ($0.073$ and $0.076\,\mu_B$ per atom), demonstrating that both are essential to capture the full itinerant response. 

The itinerant contribution also introduces sensitivity to the reservoir reference. Here $dM^{\rm orb}/d\mu\simeq0.10\,\mu_B$ per atom per eV [Fig.~\ref{fig:au}(c)]. Shifting the reference by $\pm0.5$~eV at fixed driven density matrix changes the response by approximately $\pm35\%$, without reversing its sign.

\subsection{Transition metals}\label{sec:tm}

\begin{figure}[!t]
\centering
\includegraphics[width=\columnwidth]{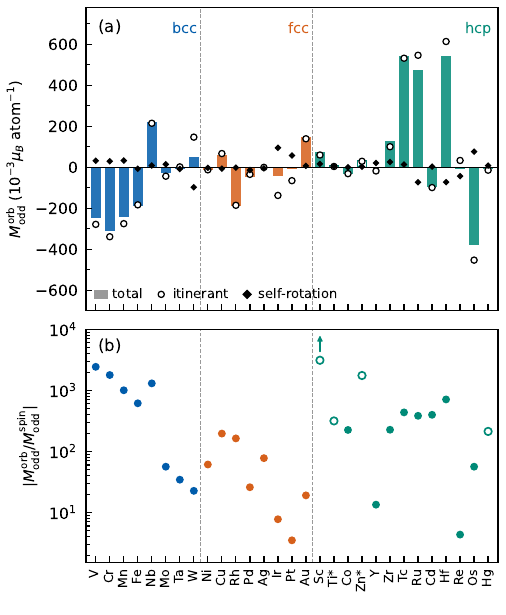}
\caption{\label{fig:survey} Orbital IFE in 29 phases treated as nonmagnetic at
$\hbar\omega=2.5$~eV, $\eta=0.1$~eV, and $\mu=E_{\rm F}$. (a) Helicity-odd orbital moment per atom at $I_0=10^{16}$~W/m$^2$: total (bars), itinerant (open circles), and self-rotation (diamonds). (b) Orbital-to-spin magnitude ratio; open symbols mark small spin denominators, $|M^{\rm spin}_{\rm odd}|<5\times10^{-5}\,\mu_B$ per atom. The arrow marks the off-scale Sc ratio ($\approx8\times10^4$). Colors distinguish bcc, fcc, and hcp phases; hatched bars and asterisks denote unconverged Ti and Zn estimates.}
\end{figure}

Figure~\ref{fig:survey} and Table~\ref{tab:tm} compare the spin
and orbital responses of 29 transition-metal phases, resolving
the latter into self-rotation and itinerant contributions.
All phases are treated as nonmagnetic in their experimental
structures, except Mn and Hg, taken as bcc and hcp, respectively.
External Wannier terms are included except for Co.

\begin{figure*}[!t]
\centering
\includegraphics[width=\textwidth]{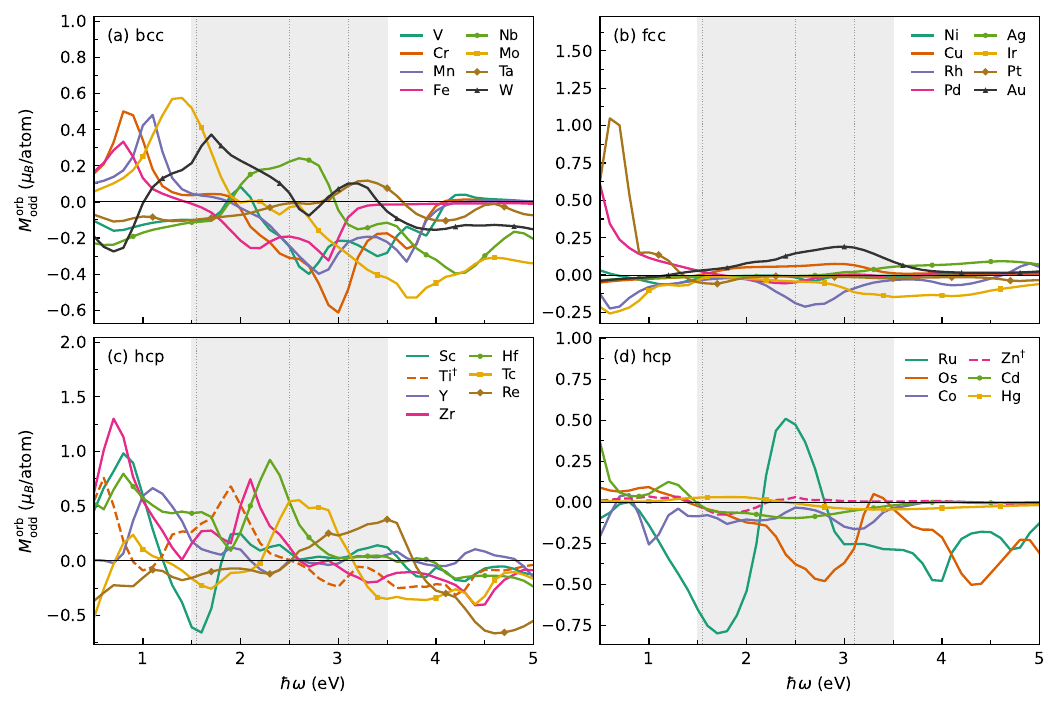}
\caption{\label{fig:tm} Helicity-odd orbital IFE of phases treated as nonmagnetic: (a) bcc, (b) fcc, and hcp metals in (c) groups 3, 4, and 7 and (d) groups 8, 9, and 12. Dashed curves denote unconverged Ti and Zn estimates.
Vertical scales differ between panels. Shading marks the $1.5$--$3.5$~eV interval; dotted lines indicate the photon energies listed in Table~\ref{tab:tm}.}
\end{figure*}

As in Au, at $2.5$~eV the itinerant magnitude exceeds the self-rotation in 24 of
the 29 phases [Fig.~\ref{fig:survey}(a)]. In 13 phases, including V, Cr, Mn, Fe, and Nb, the self-rotation is less than $12\%$ of the itinerant term. The exceptions---Ta, Ag, Ti, Y, and Re---have net orbital moments below $0.011\,\mu_B$ per atom: the itinerant term is weak in Ag and Ta, largely cancelled
by self-rotation in Y and Re, and unconverged in Ti.

In W, Ir, and Pt, the opposing self-rotation reaches $67$--$87\%$ of the itinerant magnitude, making the net moment sensitive to changes in either component. At $1.58$~eV, external Wannier terms reduce the orbital magnitude by $60$--$81\%$ in Cu, Pt, and Ir, mainly through changes in self-rotation (Table~S4~\cite{SM}). Small net moments are also reference-sensitive: shifts of $\mu$ by $0.1$~eV at fixed driven density matrix reverse the $2.5$~eV response in four converged phases and in the unconverged Ti estimate
[Fig.~S2(a)~\cite{SM}].

Despite these cancellations, the orbital magnitude exceeds the spin magnitude at $2.5$~eV in every tabulated phase [Fig.~\ref{fig:survey}(b)]. Excluding Sc, whose spin response crosses zero near this energy, the ratio ranges from about $3.5$ in Pt to $2\times10^3$ in V. Large ratios in V, Cr, Nb, and Mn combine sizable itinerant moments with weak spin responses; smaller ratios in Pt, Re, and Ir reflect orbital cancellation. Open symbols identify nearly vanishing spin
denominators, for which a large ratio need not imply a large orbital response. The self-rotation alone exceeds spin in every tabulated phase except Au. At the other tabulated energies, orbital dominance holds in every converged phase except Ir at $1.55$~eV.

The median itinerant magnitude is $0.18\,\mu_B$ per atom in groups 3--8 and $0.05\,\mu_B$ in groups 9--12, although the fixed-energy response is not monotonic with filling. Its sensitivity to the $d$-band edge is evident in Cu and Au, with itinerant magnitudes of about $0.07$ and $0.14\,\mu_B$ per atom, compared with less than $10^{-3}\,\mu_B$ in Ag. The largest itinerant magnitudes, $0.45$--$0.61\,\mu_B$ per atom, occur in hcp Hf, Ru, Tc, and Os. This does not isolate a structural enhancement, because each element is studied in only one structure, which itself follows $d$-band filling~\cite{Pettifor1970}. The hcp results refer to light along $[0001]$.

The full spectra in Fig.~\ref{fig:tm} show that twelve phases reverse their orbital sign between $1.55$ and $3.1$~eV. Although the magnitude at $2.5$~eV has no clear rank correlation with group number, its peak over $1.5$--$3.5$~eV decreases as the $d$ shell fills, whereas the peak spin response is largest in the late $5d$ metals. Section~\ref{sec:trends} examines these trends.

\section{\label{sec:discussion}Discussion}

\subsection{Origin of the orbital enhancement}\label{sec:large}

The Au decomposition illustrates the origin of the large orbital-to-spin ratio: electron and hole orbital contributions reinforce, whereas their spin contributions largely cancel. The energy weights of the excited and depleted states differ by $\hbar\omega$, allowing itinerant reinforcement through Eq.~\eqref{eq:pair}. To distinguish this moment enhancement from differences in absorption, we evaluate the moment per absorbed photon,
\begin{align}
\label{eq:perphoton}
\braket{\Delta O}(\omega)=\frac{\sum_{nm}|V_{nm}|^2(O_{mm}-O_{nn})\,\delta_\eta(E_{mn}-\hbar\omega)}{\sum_{nm}|V_{nm}|^2\,\delta_\eta(E_{mn}-\hbar\omega)},
\end{align}
where $E_{mn}=E_m-E_n$ and $\delta_\eta$ is a normalized Lorentzian of width $\eta$. Both sums include Brillouin-zone integration, with $n$ initially occupied and $m$ initially empty. The expression is written in a basis that diagonalizes the chosen moment component within each degenerate subspace; numerical evaluation uses the equivalent subspace traces.

The electron and hole orbital moments of Au (without external terms, as in Fig.~\ref{fig:au}) add throughout the sampled range $0.6$--$5$~eV. At $3.1$~eV they give $\braket{\Delta m}=1.32\,\mu_B$ per absorbed photon, predominantly from the hole. Reinforcement also occurs over most of the Nb and Pt spectra, while in Cu the hole moment dominates (Sec.~IV~A of the SM~\cite{SM}). These results show that the enhancement persists after normalization by the absorption rate.

\begin{figure}[!t]
\centering
\includegraphics[width=\columnwidth]{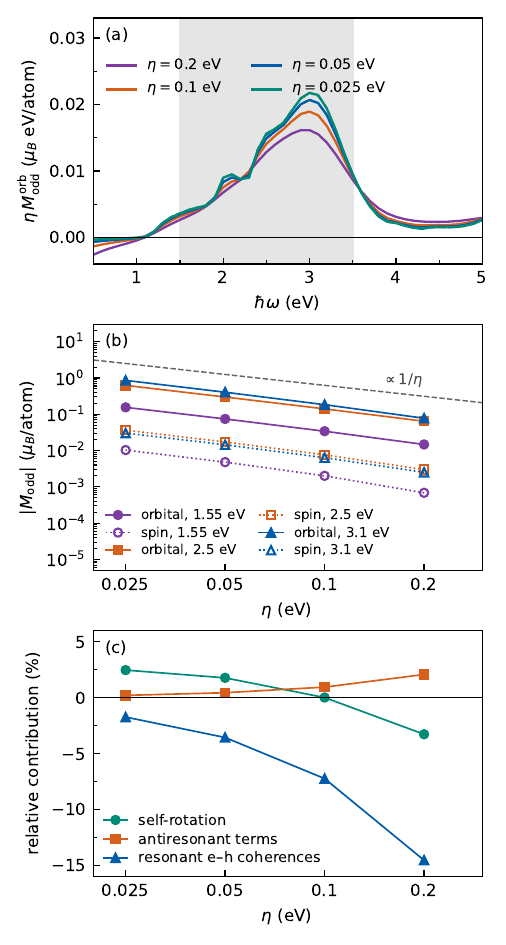}
\caption{\label{fig:eta} Linewidth dependence of the IFE of Au. (a) $\eta M^{\rm orb}_{\rm odd}$ for the indicated linewidths on a $140^3$ mesh (solid). Results on a $200^3$ mesh for the two smallest linewidths are dashed and visually indistinguishable. Shading marks $1.5$--$3.5$~eV. (b) Orbital (filled) and spin (open) moments at the indicated photon energies; the dashed guide shows $1/\eta$ scaling. (c) Self-rotation, antiresonant, and resonant electron--hole coherence contributions at $2.5$~eV, expressed as percentages of the orbital total. Negative values oppose the total. External Wannier terms are omitted.}
\end{figure}

The orbital-to-spin ratio compares two responses of the same driven state; it does not describe sequential conversion of orbital polarization into spin~\cite{Culcer2026}.

\subsection{Magnetization injection}\label{sec:injection}

Optical absorption continuously creates electron--hole pairs carrying the moment difference $\hat m_{mm}-\hat m_{nn}$. The resulting injection rate follows from the doubly resonant part, using $[(E_m-E_n-\hbar\omega)^2+\eta^2]^{-1}\to(\pi/\eta)\,\delta(E_m-E_n-\hbar\omega)$ as $\eta\to0$:
\begin{align}
\label{eq:injection}
\frac{dM_\alpha}{dt} &= \frac{2\pi}{\hbar}\int\!\frac{d^3k}{(2\pi)^3}\sum_{n}^{\rm occ}\sum_m^{\rm emp}|V_{nm}|^2\,\delta(E_m-E_n-\hbar\omega)\nonumber\\
&\qquad\times\big[\hat m^\alpha_{mm}(\mu)-\hat m^\alpha_{nn}(\mu)\big].
\end{align}
This is the Fermi golden-rule transition rate weighted by the electron--hole moment difference. As in Eq.~\eqref{eq:perphoton}, the displayed band sum is evaluated using equivalent traces within degenerate subspaces. It is the magnetization analog of optical spin and orbital injection in semiconductors~\cite{Meier1984,Nastos2007,Scali2026}, of the injection-type photocurrent responses~\cite{Sipe2000,Fregoso2018}, and of the orbital angular momentum absorbed from light in metals~\cite{Scheid2023}.

For the evaluated interband contribution, $A(\omega)=\lim_{\eta\to0}\eta M$ determines the injection rate through $\dot M_{\rm inj}=2A/\hbar$. For regular resonant manifolds and fixed nonzero inter-group splittings, the integrated inter-group coherence and antiresonant contributions remain finite and do not enter this coefficient, so the inter-group extension of $\hat m$ does not affect the injection rate. Additional degeneracies can require separate treatment (Sec.~\ref{sec:trends}).

\begin{figure*}[!t]
\centering
\includegraphics[width=\textwidth]{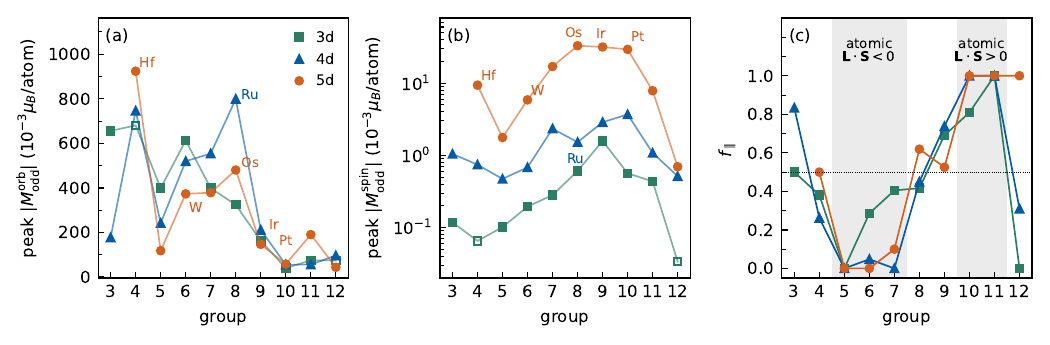}
\caption{\label{fig:trends} Periodic trends in the helicity-odd IFE. Peak magnitudes over $1.5$--$3.5$~eV of the (a) orbital and (b) spin responses for the $3d$, $4d$, and $5d$ series. Panel (b) uses a logarithmic scale;
open symbols denote unconverged Ti and Zn estimates. (c) Fraction $f_\parallel$ of sampled photon energies with parallel self-rotation and spin moments, averaged with equal weight over the electron and hole blocks.
Energies are sampled in $0.1$~eV steps over $1.5$--$3.5$~eV, excluding points with $|M_e^{\rm spin}|<5\times10^{-4}\,\mu_B$ per atom. The dotted line marks $f_\parallel=0.5$; shading indicates the atomic Hund's-rule alignment for comparison.}
\end{figure*}

The Au calculations, without external terms as in Fig.~\ref{fig:au}, support this picture (Fig.~\ref{fig:eta}). As $\eta$ decreases from $0.2$ to $0.025$~eV, $\eta M$ approaches a finite value [Fig.~\ref{fig:eta}(a)] and the coherence corrections become relatively smaller [Fig.~\ref{fig:eta}(c)]. At $2.5$~eV, linear extrapolation of $\eta M$ to $\eta=0$ from $\eta=0.1$, $0.05$, and $0.025$~eV gives $A\simeq0.016\,\mu_B$~eV per atom, corresponding to an injection rate of about $0.05\,\mu_B$ per atom per femtosecond. The itinerant contribution dominates at this energy, while the orbital-to-spin ratio changes only from $21$ to $17$ over the linewidth range [Fig.~\ref{fig:eta}(b)].

The injection rate must be distinguished from the accumulated steady-state moment. Before relaxation becomes important, $M(t)\simeq\dot M_{\rm inj}t$; a single-relaxation-time model gives $M_{\rm ss}=\tau\dot M_{\rm inj}$. Interpreting the adiabatic regularization (Appendix~\ref{app:rho}) as relaxation gives an optical-coherence decay time $\hbar/\eta$ and a population relaxation time $\tau=\hbar/(2\eta)$. This fixed relation need not hold in a metal. Energy relaxation changes the itinerant weight $\mu-E$ and the Berry curvature sampled by the carriers, while spin relaxation can follow different dynamics. The calculated steady-state orbital-to-spin ratio therefore depends on the common-linewidth assumption.

\subsection{Periodic trends and spin--orbit coupling}\label{sec:trends}

The contrasting orbital and spin trends reflect the availability of optically active $d$ states, SOC, and electron--hole cancellation. We examine these factors through the electron and hole contributions $M_e$ and $M_h$ to the spin, self-rotation, and itinerant responses (Fig.~\ref{fig:trends}). Across the transition-metal series, the peak orbital response decreases toward a filled $d$ shell [Fig.~\ref{fig:trends}(a)]. With group number as a proxy for $d$ filling, rather than a calculated $d$ occupation, the peak magnitude has a Spearman rank correlation of $-0.70$ with group number (Ti and Zn excluded). Whereas partly filled $d$ bands support transitions between states of different orbital character, $s$--$p$ states with small orbital moments become dominant toward the end of the series. This broad trend resembles that of the orbital Hall conductivity~\cite{Tanaka2008,Go2018,Salemi2022}.

The spin response instead peaks in the late $5d$ metals [Fig.~\ref{fig:trends}(b)]. While strong SOC polarizes the photoexcited carriers, the net signal remains weak because the electron and hole moments have opposite signs and nearly cancel~\cite{Mishra2025}. Across the 29 metals, the median electron--hole asymmetry ratio $\vert{}M_e+M_h\vert{}/(\vert{}M_e\vert{}+\vert{}M_h\vert{})$ is only $0.03$ for spin, compared with $0.68$ for the itinerant orbital moment. A large spin response therefore requires both strong carrier polarization and a substantial imbalance between the electron and hole terms, which explains the maxima in Os, Ir, and Pt and mirrors the trend of the spin Hall conductivity~\cite{Guo2008,Salemi2022,Morota2011}.

Spin--orbit coupling also correlates the self-rotation and spin moments of each carrier block. In the $4d$ and $5d$ series, their alignment changes from predominantly antiparallel in groups 5--7 to parallel in groups 10--11 [Fig.~\ref{fig:trends}(c)]. This filling dependence resembles Hund's third rule, which likewise fixes the relative sign of the spin and orbital Hall conductivities~\cite{Kontani2009,LeeD2021}. Here, however, the alignment involves optically excited Bloch states rather than localized atomic moments, making it a phenomenological trend rather than an atomic rule. In Ir and Pt, this large self-rotation opposes the itinerant term and reduces the net orbital response (Sec.~\ref{sec:tm}).

To isolate the role of SOC, we compare W and Pt with and without SOC at $1.55$~eV. Both orbital components collapse in Pt, whereas W retains roughly two-thirds of its moment, decreasing from $0.263$ to $0.169\,\mu_B$ per atom (Sec.~IV~B of the SM~\cite{SM}). Without SOC, ${\cal PT}$ symmetry quenches the moments of spin-only doublets, so the remaining W response is carried by inter-group coherences, with contributions from both self-rotation and the itinerant term.

The W response therefore depends on the inter-group extension of the moment matrix (Sec.~\ref{sec:status}). Replacing $\Ebar_{nm}$ by the Hermitian alternatives $\min(E_n,E_m)$ and $\max(E_n,E_m)$ preserves its sign and substantial magnitude, changing the response by about $\pm21\%$ at $1.55$~eV and $\pm6\%$ at $2.5$~eV. The block-resolved changes are given in Sec.~IV~B of the SM~\cite{SM}.

This finite-linewidth response is distinct from population injection, which vanishes in the SOC-free limit considered here unless additional orbital degeneracies contribute. Within an orbitally degenerate subspace, ${\cal PT}$ symmetry constrains the trace of the moment matrix rather than forcing the entire matrix to vanish.

\subsection{Comparison with previous work}

First-principles calculations using atom-centered orbital moments within the Keldysh formalism~\cite{Freimuth2016} likewise find orbital IFE larger than spin and a strong lifetime dependence~\cite{Adamantopoulos2025}. The principal difference lies in the orbital operator, as the atom-centered approximation captures intra-atomic self-rotation while omitting the itinerant term that dominates our Au result. At $1.55$~eV and $I=10$~GW/cm$^2$, our full orbital moment for Au reaches $1.5\times10^{-3}\,\mu_B$ per atom when $\eta$ is matched to their broadening $\Gamma=25$~meV. Depending on the linewidth convention, this value is roughly three times larger than theirs for $\eta=\Gamma$ and $1.5$ times larger for $\eta=2\Gamma$, whereas our self-rotation contribution alone is comparable in magnitude to their total moment. Similar discrepancies occur in static settings, where the atom-centered approximation also underestimates the orbital response and departs from the local-circulation term of the modern theory~\cite{Ahuja2026,Sastges2026,Lee2026}.

Atom-centered calculations for ferromagnetic Fe also found an orbital IFE that survives without SOC, at a broadening of about $0.4$~eV; there the spin response vanishes, and the orbital response arises from off-diagonal angular-momentum matrix elements~\cite{Berritta2016}. The W result of Sec.~\ref{sec:trends} is the corresponding coherence-carried response of a nonmagnetic metal.

Floquet calculations have likewise found large orbital responses, although that treatment omits the Berry-curvature (itinerant) term because an equilibrium grand potential is not defined for a periodically driven system~\cite{Tazuke2025}, whereas other Floquet treatments assign a chemical potential to the quasienergy spectrum~\cite{Topp2022,PeraltaGavensky2025}. Our formulation retains the itinerant contribution using the reservoir reference defined in Sec.~\ref{sec:itinerant}, subject to the limitations in Sec.~\ref{sec:status}.

The static occupation contribution provides a useful contrast. At zero temperature it samples the Fermi surface, where the itinerant weight $\mu-E_n$ vanishes. Optical transitions instead connect states separated by $\hbar\omega$, yielding a finite itinerant moment per electron--hole pair. For comparison, the orbital-to-spin ratios of V and Pt are roughly $3$ and $1$ in the calculated static susceptibility~\cite{Ahuja2026}, and $2\times10^3$ and $3.5$, respectively, at $2.5$~eV here (Table~\ref{tab:tm}).

The $1/\eta$ scaling of the resonant interband response differs from the lifetime-independent clean limits of free-electron, quasiclassical and Floquet treatments~\cite{HERTEL2006L1,Sharma2024,Lin2026} and from the $\tau^2$ and $\tau$-independent regimes of semiclassical and kinetic theories of the intraband response~\cite{Yoshida2026,Hasan2026}. Instead, terms with the same injection structure arise for the spin moment in quantum kinetic theories of the IFE~\cite{Sarkar2025} and for the band orbital moment in the circular photomagnetic effect of topological semimetals~\cite{Cao2024}.

\subsection{Limits of the description}\label{sec:limits}

The present calculation describes a bulk interband response within a fixed independent-particle Hamiltonian. For isolated particles, boundary conditions and screening can become important~\cite{Hurst2018,Kopasov2026}, possibly already for the $100$~nm particles of Ref.~\onlinecite{Cheng2020}. The length estimate of Sec.~\ref{sec:itinerant} provides only a heuristic guide to this regime and does not establish equilibration with a reservoir.

Optical excitation can also modify the self-consistent potential, generating interaction corrections absent from the present calculation. Equilibrium results with self-consistent bands do not establish the corresponding light-driven response~\cite{Kang2026}. Static calculations for Pt show that exchange feedback enhances the spin response much more strongly than the orbital response~\cite{Ahuja2026}, so the spin IFE of the exchange-enhanced metals Pt and Pd is more likely to be underestimated here. Its optical effect requires a time-dependent self-consistent treatment (Appendix~\ref{app:int}).

The calculation also omits intraband dynamics and responses to spatial variations of the optical field or intensity~\cite{Yoshida2026,Sarkar2025,Hasan2026,HERTEL2006L1,Hurst2018,Cardoso2026}. A current-based calculation to first order in the wave vector of the intensity envelope could test the reservoir premise and identify contributions beyond Eq.~\eqref{eq:orb}. Extracting magnetization from $\bm j_{\rm mag}=i\bm q\times\bm M$ would require separating magnetization currents from transport currents~\cite{Cooper1997}.

\section{\label{sec:summary}Conclusions}

We have formulated a gauge-covariant theory of the interband orbital IFE by combining the second-order light-induced density matrix with an orbital-moment matrix containing self-rotation and itinerant Berry-curvature contributions. The formulation recovers the zero-temperature equilibrium orbital magnetization. For the driven state, it uses the Fermi energy of the surrounding unilluminated metal as the reservoir reference for the itinerant term.

Applied to 29 transition-metal phases treated as nonmagnetic, the formalism yields an itinerant contribution that dominates the orbital response in most phases. At $2.5$~eV and a common linewidth, the orbital-to-spin magnitude ratio ranges from about $3.5$ to $2\times10^3$ among the converged phases, excluding Sc near its spin-response zero crossing. The enhancement reflects contrasting electron--hole contributions: their spin moments nearly cancel, whereas the itinerant energy weighting allows their orbital moments to reinforce.

The material trends distinguish several aspects of the response. The peak orbital magnitude generally decreases with increasing $d$-shell filling, while the peak spin response is largest in the late $5d$ metals. In Au, the resonant orbital response scales approximately as $1/\eta$, consistent with magnetization injection within the evaluated interband channel. In W, a substantial response survives without SOC at finite linewidth and is carried by inter-group coherences.

A current-based, finite-$\bm q$ treatment remains necessary to test the reservoir premise and incorporate the nonlocal, field-dressing, and intraband contributions omitted here. The formalism also extends to ferromagnetic metals, where both helicity-odd and helicity-even responses occur~\cite{magnetic_paper}. It provides a common first-principles framework for comparing spin and orbital responses and resolving the contributions of photoexcited electrons, holes, and coherences.



\begin{acknowledgments}
I thank S.~Coh for initial discussions. I acknowledge the Texas Advanced Computing Center (TACC) (http://www.tacc.utexas.edu) for providing computational resources through ACCESS grant PHY250052.
\end{acknowledgments}

\appendix

\section{\label{app:rho}Second-order density matrix}

The one-particle density matrix satisfies $i\hbar\partial_t\rho=[H_{\bm k}+W(t),\rho]$, where $W(t)=e^{\eta t/\hbar}(Ve^{i\omega t}+V^\dagger e^{-i\omega t})$. The adiabatic-switching parameter $\eta>0$ provides the energy broadening used in the response denominators~\cite{Shashi2023}. In the eigenbasis of $H_{\bm k}$, $\rho^{(0)}_{ab}=f_a\delta_{ab}$. Writing the first-order response as $\rho^{(1)}=e^{\eta t/\hbar}(Pe^{i\omega t}+Qe^{-i\omega t})$ gives
\begin{align}
P_{ab}=\frac{(f_a-f_b)\,V_{ab}}{E_a-E_b+\hbar\omega-i\eta},\quad
Q_{ab}=\frac{(f_a-f_b)\,V^\dagger_{ab}}{E_a-E_b-\hbar\omega-i\eta}.
\end{align}
For an empty state $m$ and an occupied state $n$ these reduce to $P_{mn}=-V_{mn}(D^+_{mn})^*$, $Q_{mn}=-V^*_{nm}(D^-_{mn})^*$, $P_{nm}=-V_{nm}D^-_{mn}$ and $Q_{nm}=-V^*_{mn}D^+_{mn}$, with $D^\mp$ defined as in the main text. The resonant absorption term $Q_{mn}$ contains the optical matrix element $V^\dagger_{mn}=V^*_{nm}$. The non-oscillating second-order component, $\rho^{(2)}=e^{2\eta t/\hbar}R$, satisfies $(E_a-E_b-2i\eta)R_{ab}=-\big([V,Q]+[V^\dagger,P]\big)_{ab}$. In the electron--electron block, the commutators combine as
\begin{align}
\big([V,Q]+[V^\dagger,P]\big)_{m'm}=\sum_n\Big\{V^*_{nm'}V_{nm}\big[(D^-_{m'n})^*-D^-_{mn}\big]\nonumber\\
+V_{m'n}V^*_{mn}\big[(D^+_{m'n})^*-D^+_{mn}\big]\Big\},
\end{align}
Applying the identity $(D^-_{m'n})^*-D^-_{mn}=(E_m-E_{m'}+2i\eta)(D^-_{m'n})^*D^-_{mn}$ cancels the denominator $E_{m'}-E_m-2i\eta$ exactly, leaving the product of two resonant denominators in the Liouville ordering. The same cancellation yields the hole--hole block. By contrast, in the electron--hole block the factor $(D^0_{mn})^*=(E_m-E_n-2i\eta)^{-1}$ remains, so this block lacks the product of two optical resonant denominators. Finally, evaluating ${\rm Tr}[R\,O]$ yields the second-order response in Eq.~\eqref{eq:trace}.

Equations~\eqref{eq:rho_ee}--\eqref{eq:rho_eo} are written with the resonant denominators ordered as in Ref.~\onlinecite{Shashi2023}, whose amplitude expansion carries the opposite sign of $i\eta$. By contrast, the Liouville solution derived above yields the complex-conjugate denominators—replacing $(D^-_{mn})^*D^-_{m'n}$ with $D^-_{mn}(D^-_{m'n})^*$ and $D^0_{mn}$ with $(D^0_{mn})^*$—while retaining the same optical matrix elements $V$. To see how this conjugation affects the response, note that each contribution to ${\rm Tr}[\delta\rho\,O]$ takes the form ${\rm Re}(Z^{(h)}d)={\rm Re}\,Z^{(h)}\,{\rm Re}\,d-{\rm Im}\,Z^{(h)}\,{\rm Im}\,d$, where the denominator product $d$ depends solely on the band energies and $Z^{(h)}$ combines two $V$ factors with one matrix element of $O$ for helicity $h$ (for example, $Z^{(h)}=V_{nm}V^*_{nm'}O_{mm'}$).

In a ${\cal PT}$-symmetric crystal, the antiunitary operator $\Theta={\cal PT}$ maps states at $\bm k$ onto degenerate states at the same $\bm k$, transforming the matrix elements as $V^{(h)}_{\Theta a,\Theta b}=V^{(h)}_{ba}=-(V^{(-h)}_{ab})^*$ and $O_{\Theta a,\Theta b}=-O_{ba}$ for $O=\hat m^{\rm spin},\hat m$. Relabeling the summed states by $\Theta$ leaves the trace invariant and maps $Z^{(h)}$ to $-(Z^{(-h)})^*$. After summation over the degenerate partners, the terms ${\rm Re}\,Z^{(h)}\,{\rm Re}\,d$ are helicity odd, whereas $-{\rm Im}\,Z^{(h)}\,{\rm Im}\,d$ are helicity even. Conjugating the denominators therefore leaves the helicity-odd response unchanged and reverses the helicity-even response. The two orderings consequently give identical helicity-odd responses at each $\bm k$ in the crystals considered here. When ${\cal PT}$ symmetry is broken, this equivalence is no longer guaranteed, and the Liouville ordering must be used.

\section{\label{app:equil}Equilibrium limit}

For $\delta\rho_{nm}=\delta f_n\delta_{nm}$ the trace in Eq.~\eqref{eq:orb} is $\sum_n\delta f_n\hat m_{nn}(\mu)$, and
\begin{align}
\hat m^\alpha_{nn}(\mu) &= -\frac{ie}{2\hbar}\epsilon_{\beta\gamma\alpha}\sum_{l\notin G(n)}A^\beta_{nl}\big[E_l+E_n-2\mu\big]A^\gamma_{ln}\nonumber\\
&= m^{{\rm self},\alpha}_n + \frac{e}{\hbar}(\mu-E_n)\,\Omega^\alpha_n.
\end{align}
Here $m^{{\rm self},\alpha}_n$ and $\Omega^\alpha_n$ are the self-rotation moment and Berry curvature, the diagonal elements of Eq.~\eqref{eq:selfcurv}. This diagonal matrix element gives the zero-temperature equilibrium orbital-magnetization integrand of Refs.~\onlinecite{Xiao_2005,Ceresoli_2006}, with $e>0$ and electron charge $-e$~\cite{Xiao2010}. Replacing $\delta f_n$ by $f_n$, setting $\mu=E_{\rm F}$, and integrating over the Brillouin zone therefore recovers the zero-temperature orbital magnetization.

\section{\label{app:why}Requirements for a perturbed-wavefunction expansion}

An alternative starting point is to substitute light-perturbed Bloch states, $\psi_s=b_s(u_s+\sum_mB_m^su_m)$~\cite{Shashi2023,Bhattacharyya1986}, into the equilibrium orbital-magnetization formula $M=\frac{e}{2\hbar}{\rm Im}\sum_s\int\braket{\partial u_s|\times(H+E_s-2E_{\rm F})|\partial u_s}$~\cite{Thonhauser_2005}. Such a construction requires consistent treatment of normalization, momentum derivatives and the energy reference. The gauge-dependent implementation tested in Sec.~\ref{sec:tests} does not establish a failure of the perturbed-wavefunction approach; a consistent expansion must retain all contributions listed below.

(i) {\em Normalization and hole contributions.}  The normalization factor $|b_s|^2=1-\sum_m|B_m^s|^2$ changes the occupied-state contribution. Although the moment has zero trace within a ${\cal PT}$ doublet, unequal depletion or intra-doublet coherences, described by the weight $\sum_mB^{s*}_mB^{s'}_m$, can give a finite weighted trace. These terms are retained through ${\rm Tr}[\delta\rho^{\rm oo}\hat m^{\rm oo}]$ in Eq.~\eqref{eq:orb}.

(ii) {\em Derivatives of the coefficients.}  For nondegenerate bands, the $\bm k$ derivative of $B^s_m(\bm k)\propto V^*_{sm}/(E_m-E_s-\hbar\omega)$ produces $\partial_\gamma A^\beta_{ms}$ and the diagonal connections, which are gauge covariant only in the combination
\begin{align}
A^\beta_{nm;\gamma}=\partial_\gamma A^\beta_{nm}-i(A^\gamma_{nn}-A^\gamma_{mm})A^\beta_{nm},
\end{align}
the generalized derivative of Aversa and Sipe~\cite{Aversa1995,Sipe2000}. Degenerate subspaces require the corresponding matrix-valued covariant derivative. In the present formalism, Eq.~\eqref{eq:mhat} contains derivatives of the unperturbed Bloch states, while the optical excitation enters through $\delta\rho_{\bm k}$.

(iii) {\em Nonequilibrium energy reference.}  The equilibrium formula assumes eigenstates occupied up to $E_{\rm F}$. Substituting light-perturbed states does not by itself justify retaining the original occupied-state energy $E_s$ or the reference $E_{\rm F}$ in the driven response. The present formalism makes these energy weights explicit and adopts the reservoir reference specified in Sec.~\ref{sec:itinerant}.

\section{\label{app:meso}Heuristic boundary length scale}

For an insulator, the bulk orbital magnetization is also that of a large finite sample, because the surface currents are determined by the bulk~\cite{Thonhauser_2005,Bianco2013}. For a metal, the equilibrium model of Ref.~\onlinecite{Moseni2024} illustrates the dependence of boundary contributions on the sample size and occupation broadening. The cancellation discussed there occurs in the regime
\begin{align}
\label{eq:meso}
\frac{L}{v_{\rm F}}\gg\frac{\hbar}{k_{\rm B}T}.
\end{align}
This criterion motivates a comparison between the traversal time and the broadening time in the driven system.
Replacing the thermal energy scale by $\eta$ gives the heuristic length
\begin{align}
\ell_\eta=\frac{\hbar v_{\rm F}}{\eta}.
\end{align}
For Au, $v_{\rm F}=1.4\times10^6$~m/s and $\eta=0.1$~eV give $\ell_\eta\simeq9$~nm; for the electron--phonon linewidths at $E_{\rm F}$ of Au and Cu, $11$ and $9$~meV (Supplemental Material of Ref.~\onlinecite{companionPRL}), $\ell_\eta$ is about $85$ and $115$~nm. A micrometer-scale illuminated region is therefore large compared with this estimate, whereas a $5$--$10$~nm nanoparticle~\cite{Hurst2018} is comparable in size. This estimate compares traversal and broadening times; it does not establish boundary-current cancellation or equilibration in the driven system. Carrier transport, energy relaxation, and screening may introduce additional length scales. Its relation to the reservoir assumption is discussed in Sec.~\ref{sec:itinerant}.

\section{\label{app:int}Self-consistent interaction effects}

The calculation uses a frozen effective one-particle Hamiltonian and therefore omits the light-induced change of the self-consistent potential. An equilibrium illustration is provided by Ref.~\onlinecite{Kang2026}: within Hartree--Fock theory, the orbital magnetization retains the independent-particle form evaluated with self-consistent states, whereas the magnetic susceptibility also contains the response of the self-consistent potential to the applied field.

For the second-order optical response, the induced potential must likewise be treated explicitly, for example within time-dependent Hartree--Fock or time-dependent density-functional theory. Screening and exchange can modify the spin and orbital responses differently; these corrections are not evaluated here.

\bibliography{pap}

@misc{SM,
note = {{See the Supplemental Material for the Wannier parameters and selection sensitivity, Brillouin-zone convergence tests, the effect of external Wannier terms, additional analysis of the optical response, and material trends.}}
}

@article{Salemi2022,
  title = {First-principles theory of intrinsic spin and orbital {Hall} and {Nernst} effects in metallic monoatomic crystals},
  author = {Salemi, L. and Oppeneer, P. M.},
  journal = {Phys. Rev. Mater.},
  volume = {6},
  issue = {9},
  pages = {095001},
  numpages = {12},
  year = {2022},
  month = {Sep},
  publisher = {American Physical Society},
  doi = {10.1103/PhysRevMaterials.6.095001},
  url = {https://link.aps.org/doi/10.1103/PhysRevMaterials.6.095001}
}

@article{Tanaka2008,
  title = {Intrinsic spin {Hall} effect and orbital {Hall} effect in $4d$ and $5d$ transition metals},
  author = {Tanaka, T. and Kontani, H. and Naito, M. and Naito, T. and Hirashima, D. S. and Yamada, K. and Inoue, J.},
  journal = {Phys. Rev. B},
  volume = {77},
  issue = {16},
  pages = {165117},
  numpages = {16},
  year = {2008},
  month = {Apr},
  publisher = {American Physical Society},
  doi = {10.1103/PhysRevB.77.165117},
  url = {https://link.aps.org/doi/10.1103/PhysRevB.77.165117}
}

@article{Ortiz2023,
  title = {Specular inverse {Faraday} effect in transition metals},
  author = {Ortiz, Victor H. and Mishra, Shashi B. and Vuong, Luat and Coh, Sinisa and Wilson, Richard B.},
  journal = {Phys. Rev. Mater.},
  volume = {7},
  issue = {12},
  pages = {125202},
  numpages = {8},
  year = {2023},
  month = {Dec},
  publisher = {American Physical Society},
  doi = {10.1103/PhysRevMaterials.7.125202},
  url = {https://link.aps.org/doi/10.1103/PhysRevMaterials.7.125202}
}

@article{Shashi2023,
  title = {Spin contribution to the inverse {Faraday} effect of nonmagnetic metals},
  author = {Mishra, S. B. and Coh, S.},
  journal = {Phys. Rev. B},
  volume = {107},
  issue = {21},
  pages = {214432},
  numpages = {13},
  year = {2023},
  month = {Jun},
  publisher = {American Physical Society},
  doi = {10.1103/PhysRevB.107.214432},
  url = {https://link.aps.org/doi/10.1103/PhysRevB.107.214432}
}

@article{Giannozzi2017,
  title   = {Advanced capabilities for materials modelling with {Quantum ESPRESSO}},
  author  = {Giannozzi, Paolo and Andreussi, Oliviero and Brumme, Thomas and Bunau, Olivier and Buongiorno Nardelli, Matteo and Calandra, Matteo and Car, Roberto and Cavazzoni, Carlo and Ceresoli, Davide and Cococcioni, Matteo and Colonna, Nicola and Carnimeo, Iuri and Dal Corso, Andrea and de Gironcoli, Stefano and Delugas, Piero and DiStasio Jr., Robert A. and Ferretti, Andrea and Floris, Andrea and Fratesi, Guido and Fugallo, Giorgio and Gebauer, Ralph and Gerstmann, Uwe and Giustino, Feliciano and Gorni, Tommaso and Jia, Jia and Kawamura, Mikito and Ko, Hsin-Yu and Kokalj, Anton and K{\"u}{\c{c}}{\"u}kbenli, Emine and Lazzeri, Michele and Marsili, Maurizio and Marzari, Nicola and Mauri, Francesco and Nguyen, Nguyen L. and Nguyen, Hung-Viet and Otero-de-la-Roza, Alberto and Paulatto, Lorenzo and Ponc{\'e}, Samuel and Rocca, Dario and Sabatini, Riccardo and Santra, Biswajit and Schlipf, Martin and Seitsonen, Ari P. and Smogunov, Alexander and Timrov, Iurii and Thonhauser, Timo and Umari, Paolo and Vast, Nicolas and Wu, Xiaochuan and Baroni, Stefano},
  journal = {J. Phys.: Condens. Matter},
  volume  = {29},
  number  = {46},
  pages   = {465901},
  year    = {2017},
  doi     = {10.1088/1361-648X/aa8f79},
  url = {https://doi.org/10.1088/1361-648x/aa8f79}
}

@article{Pershan1966,
  title = {Theoretical Discussion of the Inverse {Faraday} Effect, Raman Scattering, and Related Phenomena},
  author = {Pershan, P. S. and van der Ziel, J. P. and Malmstrom, L. D.},
  journal = {Phys. Rev.},
  volume = {143},
  issue = {2},
  pages = {574--583},
  numpages = {0},
  year = {1966},
  month = {Mar},
  publisher = {American Physical Society},
  doi = {10.1103/PhysRev.143.574},
  url = {https://link.aps.org/doi/10.1103/PhysRev.143.574}
}

@article{Hurst2018,
  title = {Magnetic moment generation in small gold nanoparticles via the plasmonic inverse {Faraday} effect},
  author = {Hurst, J. and Oppeneer, P. M. and Manfredi, G. and Hervieux, P.-A.},
  journal = {Phys. Rev. B},
  volume = {98},
  issue = {13},
  pages = {134439},
  numpages = {10},
  year = {2018},
  month = {Oct},
  publisher = {American Physical Society},
  doi = {10.1103/PhysRevB.98.134439},
  url = {https://link.aps.org/doi/10.1103/PhysRevB.98.134439}
}

@article{Cheng2020,
  title = {Light-induced magnetism in plasmonic gold nanoparticles},
  author = {Cheng, O. H.-C. and Son, D. H. and Sheldon, M.},
  journal = {Nat. Photon},
  volume = {14},
  pages = {365--368},
  year = {2020},
  doi = {10.1038/s41566-020-0603-3},
  url = {https://doi.org/10.1038/s41566-020-0603-3}
}

@article{van1965,
  title = {Optically-Induced Magnetization Resulting from the Inverse {Faraday} Effect},
  author = {van der Ziel, J. P. and Pershan, P. S. and Malmstrom, L. D.},
  journal = {Phys. Rev. Lett.},
  volume = {15},
  issue = {5},
  pages = {190--193},
  numpages = {0},
  year = {1965},
  month = {Aug},
  publisher = {American Physical Society},
  doi = {10.1103/PhysRevLett.15.190},
  url = {https://link.aps.org/doi/10.1103/PhysRevLett.15.190}
}

@article{HERTEL2006L1,
title = {Theory of the inverse {Faraday} effect in metals},
journal = {J. Magn. Magn. Mater.},
volume = {303},
number = {1},
pages = {L1-L4},
year = {2006},
issn = {0304-8853},
doi = {10.1016/j.jmmm.2005.10.225},
url = {https://doi.org/10.1016/j.jmmm.2005.10.225},
author = {Riccardo Hertel}
}

@article{VANSETTEN201839,
title = {The PseudoDojo: Training and grading a 85 element optimized norm-conserving pseudopotential table},
journal = {Comput. Phys. Commun.},
volume = {226},
pages = {39-54},
year = {2018},
issn = {0010-4655},
doi = {https://doi.org/10.1016/j.cpc.2018.01.012},
url = {https://www.sciencedirect.com/science/article/pii/S0010465518300250},
author = {M.J. {van Setten} and M. Giantomassi and E. Bousquet and M.J. Verstraete and D.R. Hamann and X. Gonze and G.-M. Rignanese}
}

@article{Perdew_1996,
  title = {Generalized Gradient Approximation Made Simple},
  author = {Perdew, J. P. and Burke, K. and Ernzerhof, M.},
  journal = {Phys. Rev. Lett.},
  volume = {77},
  issue = {18},
  pages = {3865--3868},
  numpages = {0},
  year = {1996},
  month = {Oct},
  publisher = {American Physical Society},
  doi = {10.1103/PhysRevLett.77.3865},
  url = {https://link.aps.org/doi/10.1103/PhysRevLett.77.3865}
}

@article{Wang2006,
  title = {Ab initio calculation of the anomalous {Hall} conductivity by {Wannier} interpolation},
  author = {Wang, Xinjie and Yates, Jonathan R. and Souza, Ivo and Vanderbilt, David},
  journal = {Phys. Rev. B},
  volume = {74},
  issue = {19},
  pages = {195118},
  numpages = {15},
  year = {2006},
  month = {Nov},
  publisher = {American Physical Society},
  doi = {10.1103/PhysRevB.74.195118},
  url = {https://link.aps.org/doi/10.1103/PhysRevB.74.195118}
}

@article{Marzari2012,
  title = {Maximally localized {Wannier} functions: Theory and applications},
  author = {Marzari, N. and Mostofi, A. A. and Yates, J. R. and Souza, I. and Vanderbilt, D.},
  journal = {Rev. Mod. Phys.},
  volume = {84},
  issue = {4},
  pages = {1419--1475},
  numpages = {0},
  year = {2012},
  month = {Oct},
  publisher = {American Physical Society},
  doi = {10.1103/RevModPhys.84.1419},
  url = {https://link.aps.org/doi/10.1103/RevModPhys.84.1419}
}

@article{Battiato2014,
  title = {Quantum theory of the inverse {Faraday} effect},
  author = {Battiato, M. and Barbalinardo, G. and Oppeneer, P. M.},
  journal = {Phys. Rev. B},
  volume = {89},
  issue = {1},
  pages = {014413},
  numpages = {9},
  year = {2014},
  month = {Jan},
  publisher = {American Physical Society},
  doi = {10.1103/PhysRevB.89.014413},
  url = {https://link.aps.org/doi/10.1103/PhysRevB.89.014413}
}

@article{gao2020topological,
  url = {https://arxiv.org/abs/2009.13392},
  author = {Gao, Yang and Wang, Chong and Xiao, Di},
  title = {Topological Inverse {Faraday} Effect in Weyl Semimetals},
  publisher = {arXiv},
  journal = {arXiv:2009.13392},
  year = {2020},
  copyright = {arXiv.org perpetual, non-exclusive license}
}

@article{Freimuth2016,
  title = {Laser-induced torques in metallic ferromagnets},
  author = {Freimuth, F. and Bl\"ugel, S. and Mokrousov, Y.},
  journal = {Phys. Rev. B},
  volume = {94},
  issue = {14},
  pages = {144432},
  numpages = {10},
  year = {2016},
  month = {Oct},
  publisher = {American Physical Society},
  doi = {10.1103/PhysRevB.94.144432},
  url = {https://link.aps.org/doi/10.1103/PhysRevB.94.144432}
}

@article{Sarkar2025,
doi = {10.1088/1367-2630/ae1868},
url = {https://doi.org/10.1088/1367-2630/ae1868},
year = {2025},
month = {nov},
publisher = {IOP Publishing},
volume = {27},
number = {11},
pages = {113503},
author = {Sarkar, Sayan and Das, Sunit and Mandal, Debottam and Agarwal, Amit},
title = {Light-induced nonlinear resonant spin magnetization},
journal = {New J. Phys.}
}

@article{Bhattacharyya1986,
	doi = {10.1088/0305-4470/19/1/012},
	year = 1986,
	month = {jan},
	publisher = {{IOP} Publishing},
	volume = {19},
	number = {1},
	pages = {67--89},
	author = {K Bhattacharyya and D Mukherjee},
	title = {Perturbative quantum dynamics: variants of the Dirac method},
	journal = {J. Phys. A: Math. Gen.},
  url = {https://doi.org/10.1088/0305-4470/19/1/012}
}

@article{Berritta2016,
  title = {Ab Initio Theory of Coherent Laser-Induced Magnetization in Metals},
  author = {Berritta, M. and Mondal, R. and Carva, K. and Oppeneer, P. M.},
  journal = {Phys. Rev. Lett.},
  volume = {117},
  issue = {13},
  pages = {137203},
  numpages = {5},
  year = {2016},
  publisher = {American Physical Society},
  doi = {10.1103/PhysRevLett.117.137203},
  url = {https://doi.org/10.1103/PhysRevLett.117.137203}
}

@article{Thonhauser_2005,
  title = {Orbital Magnetization in Periodic Insulators},
  author = {Thonhauser, T. and Ceresoli, Davide and Vanderbilt, David and Resta, R.},
  journal = {Phys. Rev. Lett.},
  volume = {95},
  issue = {13},
  pages = {137205},
  numpages = {4},
  year = {2005},
  month = {Sep},
  publisher = {American Physical Society},
  doi = {10.1103/PhysRevLett.95.137205},
  url = {https://link.aps.org/doi/10.1103/PhysRevLett.95.137205}
}

@article{Xiao_2005,
  title = {Berry Phase Correction to Electron Density of States in Solids},
  author = {Xiao, Di and Shi, Junren and Niu, Qian},
  journal = {Phys. Rev. Lett.},
  volume = {95},
  issue = {13},
  pages = {137204},
  numpages = {4},
  year = {2005},
  month = {Sep},
  publisher = {American Physical Society},
  doi = {10.1103/PhysRevLett.95.137204},
  url = {https://link.aps.org/doi/10.1103/PhysRevLett.95.137204}
}

@article{Ceresoli_2006,
  title = {Orbital magnetization in crystalline solids: Multi-band insulators, Chern insulators, and metals},
  author = {Ceresoli, Davide and Thonhauser, T. and Vanderbilt, David and Resta, R.},
  journal = {Phys. Rev. B},
  volume = {74},
  issue = {2},
  pages = {024408},
  numpages = {13},
  year = {2006},
  month = {Jul},
  publisher = {American Physical Society},
  doi = {10.1103/PhysRevB.74.024408},
  url = {https://link.aps.org/doi/10.1103/PhysRevB.74.024408}
}

@article{Shi_2007,
  title = {Quantum Theory of Orbital Magnetization and Its Generalization to Interacting Systems},
  author = {Shi, Junren and Vignale, G. and Xiao, Di and Niu, Qian},
  journal = {Phys. Rev. Lett.},
  volume = {99},
  issue = {19},
  pages = {197202},
  numpages = {4},
  year = {2007},
  month = {Nov},
  publisher = {American Physical Society},
  doi = {10.1103/PhysRevLett.99.197202},
  url = {https://link.aps.org/doi/10.1103/PhysRevLett.99.197202}
}

@article{Lopez2012,
  title = {{Wannier}-based calculation of the orbital magnetization in crystals},
  author = {Lopez, M. G. and Vanderbilt, David and Thonhauser, T. and Souza, Ivo},
  journal = {Phys. Rev. B},
  volume = {85},
  issue = {1},
  pages = {014435},
  numpages = {12},
  year = {2012},
  publisher = {American Physical Society},
  doi = {10.1103/PhysRevB.85.014435},
  url = {https://doi.org/10.1103/PhysRevB.85.014435}
}

@article{Andrei_2011,
  title = {Orbital magnetoelectric coupling at finite electric field},
  author = {Malashevich, Andrei and Vanderbilt, David and Souza, Ivo},
  journal = {Phys. Rev. B},
  volume = {83},
  issue = {9},
  pages = {092407},
  numpages = {4},
  year = {2011},
  month = {Mar},
  publisher = {American Physical Society},
  doi = {10.1103/PhysRevB.83.092407},
  url = {https://link.aps.org/doi/10.1103/PhysRevB.83.092407}
}

@article{Scheid2019,
  title = {Ab initio theory of magnetization induced by light absorption in ferromagnets},
  author = {Scheid, P. and Malinowski, G. and Mangin, S. and Leb\`egue, S.},
  journal = {Phys. Rev. B},
  volume = {100},
  issue = {21},
  pages = {214402},
  numpages = {5},
  year = {2019},
  month = {Dec},
  publisher = {American Physical Society},
  doi = {10.1103/PhysRevB.100.214402},
  url = {https://doi.org/10.1103/PhysRevB.100.214402}
}

@article{Hamann2013,
  title = {Optimized norm-conserving Vanderbilt pseudopotentials},
  author = {Hamann, D. R.},
  journal = {Phys. Rev. B},
  volume = {88},
  issue = {8},
  pages = {085117},
  numpages = {10},
  year = {2013},
  month = {Aug},
  publisher = {American Physical Society},
  doi = {10.1103/PhysRevB.88.085117},
  url = {https://link.aps.org/doi/10.1103/PhysRevB.88.085117}
}

@article{Stepan2021,
  title = {High performance {Wannier} interpolation of Berry curvature and related quantities with {Wannier}Berri code},
  author = {Tsirkin, S. S.},
  journal = {npj Comput. Mater.},
  volume = {7},
  issue = {1},
  pages = {33},
  year = {2021},
  doi = {10.1038/s41524-021-00498-5},
  url = {https://doi.org/10.1038/s41524-021-00498-5}
}

@article{Guo2008,
  title = {Intrinsic Spin {Hall} Effect in Platinum: First-Principles Calculations},
  author = {Guo, G. Y. and Murakami, S. and Chen, T.-W. and Nagaosa, N.},
  journal = {Phys. Rev. Lett.},
  volume = {100},
  issue = {9},
  pages = {096401},
  numpages = {4},
  year = {2008},
  month = {Mar},
  publisher = {American Physical Society},
  doi = {10.1103/PhysRevLett.100.096401},
  url = {https://link.aps.org/doi/10.1103/PhysRevLett.100.096401}
}

@article{Pizzi2020,
	doi = {10.1088/1361-648x/ab51ff},
	year = 2020,
	month = {jan},
	publisher = {{IOP} Publishing},
	volume = {32},
	number = {16},
	pages = {165902},
	author = {G. Pizzi and \textit{et al.}},
	title = {{Wannier}90 as a community code: new features and applications},
	journal = {J. Phys.: Condens. Matter},
  url = {https://doi.org/10.1088/1361-648x/ab51ff}
}

@article{Pitaevskii1960,
  title={Electric forces in a transparent dispersive medium},
  author={Pitaevskii, L. P.},
  journal={Sov. Phys. JETP},
  volume={12},
  pages={1008},
  year={1961},
  url = {http://jetp.ras.ru/cgi-bin/e/index/e/12/5/p1008?a=list}
}

@article{Bhowal2021,
  title={Orbital {H}all effect as an alternative to valley {H}all effect in gapped graphene},
  author={Bhowal, Sayantika and Vignale, Giovanni},
  journal={Phys. Rev. B},
  volume={103},
  pages={195309},
  year={2021},
  doi={10.1103/PhysRevB.103.195309},
  url = {https://doi.org/10.1103/PhysRevB.103.195309}
}

@article{Bianco2013,
  title={Orbital magnetization as a local property},
  author={Bianco, Raffaello and Resta, Raffaele},
  journal={Phys. Rev. Lett.},
  volume={110},
  pages={087202},
  year={2013},
  doi={10.1103/PhysRevLett.110.087202},
  url = {https://doi.org/10.1103/PhysRevLett.110.087202}
}

@article{Aversa1995,
  title={Nonlinear optical susceptibilities of semiconductors: Results with a length-gauge analysis},
  author={Aversa, Claudio and Sipe, J. E.},
  journal={Phys. Rev. B},
  volume={52},
  pages={14636},
  year={1995},
  doi={10.1103/PhysRevB.52.14636},
  url = {https://doi.org/10.1103/PhysRevB.52.14636}
}

@article{Xiao2010,
  title={Berry phase effects on electronic properties},
  author={Xiao, Di and Chang, Ming-Che and Niu, Qian},
  journal={Rev. Mod. Phys.},
  volume={82},
  pages={1959},
  year={2010},
  doi={10.1103/RevModPhys.82.1959},
  url = {https://doi.org/10.1103/RevModPhys.82.1959}
}

@article{Sipe2000,
  title={Second-order optical response in semiconductors},
  author={Sipe, J. E. and Shkrebtii, A. I.},
  journal={Phys. Rev. B},
  volume={61},
  pages={5337},
  year={2000},
  doi={10.1103/PhysRevMaterials.7.125202},
  url = {https://doi.org/10.1103/PhysRevMaterials.7.125202}
}

@unpublished{magnetic_paper,
  author={Mishra, Shashi B.},
  title={Spin contribution to the inverse {F}araday effect of magnetic metals},
  note={in preparation},
  year={2026}
}

@article{Adamantopoulos2025,
  title={Light-induced orbital and spin magnetism in 3d, 4d, and 5d transition metals},
  author={Adamantopoulos, Theodoros and Go, Dongwook and Oppeneer, Peter M. and Mokrousov, Yuriy},
  journal={npj Spintronics},
  volume={3},
  pages={27},
  year={2025},
  doi={10.1038/s44306-025-00089-w},
  url = {https://doi.org/10.1038/s44306-025-00089-w}
}

@article{Fregoso2018,
  title={Jerk current: A novel bulk photovoltaic effect},
  author={Fregoso, Benjamin M. and Muniz, Rodrigo A. and Sipe, J. E.},
  journal={Phys. Rev. Lett.},
  volume={121},
  pages={176604},
  year={2018},
  doi={10.1103/PhysRevLett.121.176604},
  url = {https://doi.org/10.1103/PhysRevLett.121.176604}
}

@article{Sharma2024,
  title={Light-induced orbital magnetism in metals via inverse Faraday effect},
  author={Sharma, P. and Balatsky, A. V.},
  journal={Phys. Rev. B},
  volume={110},
  pages={094302},
  year={2024},
  doi = {10.1103/PhysRevB.110.094302},
  url = {https://doi.org/10.1103/PhysRevB.110.094302}
}

@article{Kang2026,
  title = {Orbital Magnetization and Magnetic Susceptibility of Interacting Electrons},
  author = {Kang, Jian and Wang, Minxuan and Vafek, Oskar},
  journal = {Phys. Rev. Lett.},
  volume = {137},
  issue = {10},
  pages = {106703},
  numpages = {7},
  year = {2026},
  month = {Sep},
  publisher = {American Physical Society},
  doi = {10.1103/9l9c-mp3t},
  url = {https://link.aps.org/doi/10.1103/9l9c-mp3t}
}

@article{Moseni2024,
  title = {Orbital magnetization of a metal is not a bulk property in the mesoscopic regime},
  author = {Moseni, Kevin and Coh, Sinisa},
  journal = {Phys. Rev. B},
  volume = {109},
  issue = {17},
  pages = {174431},
  numpages = {10},
  year = {2024},
  month = {May},
  publisher = {American Physical Society},
  doi = {10.1103/PhysRevB.109.174431},
  url = {https://link.aps.org/doi/10.1103/PhysRevB.109.174431}
}

@article{Culcer2026,
  title = {Orbital-geometric spin response: inter-band coherence versus orbital-to-spin conversion},
  author = {Culcer, Dimitrie},
  year = {2026},
  journal = {arXiv:2609.12093},
  url = {https://arxiv.org/abs/2609.12093}
}

@article{Nukui2025,
  title = {Light-Induced Torque in Ferromagnetic Metals via Orbital Angular Momentum Generated by Photon Helicity},
  author = {Nukui, Koki and Iihama, Satoshi and Ishibashi, Kazuaki and Yamashita, Shogo and Sakuma, Akimasa and Scheid, Philippe and Malinowski, Gr\'egory and Hehn, Michel and Mangin, St\'ephane and Mizukami, Shigemi},
  journal = {Phys. Rev. Lett.},
  volume = {134},
  pages = {016701},
  year = {2025},
  doi = {10.1103/PhysRevLett.134.016701},
  url = {https://doi.org/10.1103/PhysRevLett.134.016701}
}

@article{Mishra2025,
  title = {Inverse {Faraday} effect in $3d$, $4d$, and $5d$ transition metals},
  author = {Mishra, Shashi B.},
  journal = {Phys. Rev. B},
  volume = {111},
  pages = {174413},
  year = {2025},
  doi = {10.1103/PhysRevB.111.174413}
}

@article{Tazuke2025,
  title = {Formulation of the orbital magnetic moment in multiorbital tight-binding models: Application to the inverse {Faraday} effect},
  author = {Tazuke, Kosuke and Morimoto, Takahiro and Kitamura, Sota},
  journal = {Phys. Rev. B},
  volume = {112},
  pages = {155134},
  year = {2025},
  doi = {10.1103/gmnv-cwvr}
}

@article{Yoshida2026,
  title = {Light-induced magnetization by quantum geometry},
  author = {Yoshida, Hiroki and Yokoyama, Takehito},
  journal = {Phys. Rev. B},
  volume = {114},
  pages = {094430},
  year = {2026},
  doi = {10.1103/w2z4-wq53},
}

@article{Cardoso2026,
  title = {Orbital inverse {Faraday} and {Cotton}-{Mouton} effects in {Hall} fluids},
  author = {Cardoso, Gabriel and Sylju{\aa}sen, Erlend and Balatsky, Alexander V.},
  journal = {Phys. Rev. Lett.},
  volume = {136},
  pages = {016502},
  year = {2026},
  doi = {10.1103/z4db-gt69}
}

@article{Topp2022,
  title = {Orbital magnetization of {Floquet} topological systems},
  author = {Topp, Gabriel E. and T\"orm\"a, P\"aivi and Kennes, Dante M. and Mitra, Aditi},
  journal = {Phys. Rev. B},
  volume = {105},
  pages = {195426},
  year = {2022},
  doi = {10.1103/PhysRevB.105.195426}
}

@article{PeraltaGavensky2025,
  title = {The {St\v{r}eda} formula for {Floquet} systems: Topological invariants and quantized anomalies from {Ces\`aro} summation},
  author = {Peralta Gavensky, Lucila and Usaj, Gonzalo and Goldman, Nathan},
  journal = {Phys. Rev. X},
  volume = {15},
  pages = {031067},
  year = {2025},
  doi = {10.1103/b3pw-my97}
}

@article{Culcer2005,
  title = {Coherent wave-packet evolution in coupled bands},
  author = {Culcer, Dimitrie and Yao, Yugui and Niu, Qian},
  journal = {Phys. Rev. B},
  volume = {72},
  pages = {085110},
  year = {2005},
  doi = {10.1103/PhysRevB.72.085110}
}

@article{Cysne2022,
  title = {Orbital {Hall} effect in bilayer transition metal dichalcogenides: From the intra-atomic approximation to the {Bloch} states orbital magnetic moment approach},
  author = {Cysne, Tarik P. and Bhowal, Sayantika and Vignale, Giovanni and Rappoport, Tatiana G.},
  journal = {Phys. Rev. B},
  volume = {105},
  pages = {195421},
  year = {2022},
  doi = {10.1103/PhysRevB.105.195421}
}

@article{Pezo2022,
  title = {Orbital {Hall} effect in crystals: Interatomic versus intra-atomic contributions},
  author = {Pezo, Armando and Garc\'{\i}a Ovalle, Diego and Manchon, Aur\'elien},
  journal = {Phys. Rev. B},
  volume = {106},
  pages = {104414},
  year = {2022},
  doi = {10.1103/PhysRevB.106.104414}
}

@article{Hasan2026,
  title = {Unified theory of spin and orbital inverse {Faraday} effects in {Rashba} metals},
  author = {Hasan, Jaglul and Dzero, Maxim and Setty, Chandan},
  year = {2026},
  journal = {arXiv:2603.13187},
  url = {https://arxiv.org/abs/2603.13187}
}

@article{Lin2026,
  title = {Gentle {Floquet} control of orbital {Hall} effect and orbital inverse {Faraday} effect},
  author = {Lin, Pei-Han and Moessner, Roderich and Kiselev, Egor I.},
  year = {2026},
  journal = {arXiv:2610.10109},
  url = {https://arxiv.org/abs/2610.10109}
}

@article{Lee2026,
  title = {Anatomy of the modern theory of orbital magnetism from first principles: Term-by-term analysis in the gauge-covariant formalism},
  author = {Lee, Hojun and Baek, Insu and Sastges, Mirco and Mokrousov, Yuriy and Lee, Hyun-Woo and Go, Dongwook},
  journal = {Phys. Rev. B},
  volume = {113},
  pages = {214449},
  year = {2026},
  doi = {10.1103/k1l2-g57n}
}

@article{Ado2026,
  title = {Magnetic moment of electrons in systems with spin-orbit coupling},
  author = {Ado, Ivan A. and Titov, Mikhail and Duine, Rembert A. and Brataas, Arne},
  journal = {SciPost Phys.},
  volume = {20},
  pages = {104},
  year = {2026},
  doi = {10.21468/SciPostPhys.20.4.104}
}

@article{Scheid2023,
  title = {Light-absorbed orbital angular momentum in the linear response regime},
  author = {Scheid, Philippe and Mangin, St\'ephane and Leb\`egue, S\'ebastien},
  year = {2023},
  journal = {arXiv:2311.14774},
  url = {https://arxiv.org/abs/2311.14774}
}

@article{Sastges2026,
  title = {Gauge-covariant theory of the orbital {Hall} effect: role of itinerant orbital currents and a non-{Kubo} contribution},
  author = {Sastges, Mirco and Baek, Insu and Lee, Hojun and Lee, Hyun-Woo and Mokrousov, Yuriy and Go, Dongwook},
  year = {2026},
  journal = {arXiv:2604.08280},
  url = {https://arxiv.org/abs/2604.08280}
}

@article{Ahuja2026,
  title = {Local and itinerant orbital contributions to the gyromagnetic response of paramagnetic metals},
  author = {Ahuja, Garima and Sastges, Mirco and Go, Dongwook and Narasimhan, Shobhana and Bl\"ugel, Stefan and Mokrousov, Yuriy},
  year = {2026},
  journal = {arXiv:2611.03426},
  url = {https://arxiv.org/abs/2611.03426}
}

@article{Kontani2009,
  title = {Giant Orbital {Hall} Effect in Transition Metals: Origin of Large Spin and Anomalous {Hall} Effects},
  author = {Kontani, H. and Tanaka, T. and Hirashima, D. S. and Yamada, K. and Inoue, J.},
  journal = {Phys. Rev. Lett.},
  volume = {102},
  pages = {016601},
  year = {2009},
  doi = {10.1103/PhysRevLett.102.016601}
}

@article{Go2018,
  title = {Intrinsic Spin and Orbital {Hall} Effects from Orbital Texture},
  author = {Go, Dongwook and Jo, Daegeun and Kim, Changyoung and Lee, Hyun-Woo},
  journal = {Phys. Rev. Lett.},
  volume = {121},
  pages = {086602},
  year = {2018},
  doi = {10.1103/PhysRevLett.121.086602}
}

@article{Morota2011,
  title = {Indication of intrinsic spin {Hall} effect in $4d$ and $5d$ transition metals},
  author = {Morota, M. and Niimi, Y. and Ohnishi, K. and Wei, D. H. and Tanaka, T. and Kontani, H. and Kimura, T. and Otani, Y.},
  journal = {Phys. Rev. B},
  volume = {83},
  pages = {174405},
  year = {2011},
  doi = {10.1103/PhysRevB.83.174405}
}

@article{LeeD2021,
  title = {Orbital torque in magnetic bilayers},
  author = {Lee, Dongjoon and Go, Dongwook and Park, Hyeon-Jong and others},
  journal = {Nat. Commun.},
  volume = {12},
  pages = {6710},
  year = {2021},
  doi = {10.1038/s41467-021-26650-9}
}

@book{Meier1984,
  title = {Optical Orientation},
  editor = {Meier, F. and Zakharchenya, B. P.},
  series = {Modern Problems in Condensed Matter Sciences},
  volume = {8},
  publisher = {North-Holland},
  address = {Amsterdam},
  year = {1984}
}

@unpublished{companionPRL,
  author={Mishra, Shashi B.},
  title={Light-induced orbital magnetization and {Kerr} response of metals},
  note={(submitted)},
  year={2026}
}

@article{Cao2024,
  author = {Cao, Jin and Zeng, Chuanchang and Li, Xiao-Ping and Wang, Maoyuan and Yang, Shengyuan A. and Yu, Zhi-Ming and Yao, Yugui},
  title = {Low-frequency divergence of circular photomagnetic effect in topological semimetals},
  journal = {Phys. Rev. B},
  volume = {110},
  pages = {L041114},
  year = {2024},
  doi = {10.1103/PhysRevB.110.L041114}
}

@article{Nastos2007,
  author = {Nastos, F. and Rioux, J. and Strimas-Mackey, M. and Mendoza, Bernardo S. and Sipe, J. E.},
  title = {Full band structure {LDA} and $k\cdot p$ calculations of optical spin-injection},
  journal = {Phys. Rev. B},
  volume = {76},
  pages = {205113},
  year = {2007},
  doi = {10.1103/PhysRevB.76.205113}
}

@article{Scali2026,
  author = {Scali, Francesco and Finazzi, Marco and Bottegoni, Federico and Zucchetti, Carlo},
  title = {Optically induced orbital polarization in bulk {Ge} and {GaAs}},
  journal = {Phys. Rev. Res.},
  volume = {8},
  pages = {023163},
  year = {2026},
  doi = {10.1103/c71s-44nt}
}

@article{Choi2019,
  author = {Choi, Gyung-Min and Park, Hee Gyum and Min, Byoung-Chul},
  title = {The orbital moment and field-like torque driven by the inverse {Faraday} effect in metallic ferromagnets},
  journal = {J. Magn. Magn. Mater.},
  volume = {474},
  pages = {132--136},
  year = {2019},
  doi = {10.1016/j.jmmm.2018.10.117}
}

@article{Kopasov2026,
  author = {Kopasov, A. A. and Mel'nikov, A. S.},
  title = {Coulomb screening of the orbital inverse {Faraday} effect in finite-size diffusive conductors},
  journal = {arXiv:2611.09068},
  year = {2026},
  url = {https://arxiv.org/abs/2611.09068}
}

@article{Cooper1997,
  title = {Thermoelectric response of an interacting two-dimensional electron gas in a quantizing magnetic field},
  author = {Cooper, N. R. and Halperin, B. I. and Ruzin, I. M.},
  journal = {Phys. Rev. B},
  volume = {55},
  pages = {2344},
  year = {1997},
  doi = {10.1103/PhysRevB.55.2344}
}

@article{Chen1995,
  title = {Experimental Confirmation of the {X}-Ray Magnetic Circular Dichroism Sum Rules for Iron and Cobalt},
  author = {Chen, C. T. and Idzerda, Y. U. and Lin, H.-J. and Smith, N. V. and Meigs, G. and Chaban, E. and Ho, G. H. and Pellegrin, E. and Sette, F.},
  journal = {Phys. Rev. Lett.},
  volume = {75},
  pages = {152--155},
  year = {1995},
  doi = {10.1103/PhysRevLett.75.152}
}

@article{Pettifor1970,
  title = {Theory of the crystal structures of transition metals},
  author = {Pettifor, D. G.},
  journal = {J. Phys. C: Solid State Phys.},
  volume = {3},
  number = {2},
  pages = {367},
  year = {1970},
  doi = {10.1088/0022-3719/3/2/018}
}

\end{document}


\title{Supplemental Material:\\ Orbital contribution to the inverse Faraday effect of metals\\ from the modern theory of orbital magnetization}
\author{Shashi B. Mishra}
\thanks{Current address: Department of Electrical and Computer Engineering, University of Maryland, College Park, Maryland 20742, USA}
\affiliation{Mechanical Engineering, University of California, Riverside, California 92521, USA}
\date{\today}
\maketitle

Unless otherwise stated, light propagates along $\hat z$, $\eta=0.1$~eV, and $\mu=E_{\rm F}$. Moments are reported per atom at the reference intensity $I_0=10^{16}$~W/m$^2$.

\section{Wannier representation and selection sensitivity}\label{sec:sel}

Table~\ref{tab:sm_windows} lists the selected disentanglement windows and symmetry diagnostics for each structure. Candidate Wannier sets were first screened by the median splitting of the interpolated ${\cal PT}$ doublets on a $10^3$ $k$-mesh (degeneracy tolerance $\Delta=10^{-3}$~eV) and then ranked by the helicity-even residual,
\begin{equation}
r_{\rm even}=\frac{\max_{\omega}|M^{\rm orb}_{\rm even}(\omega)|}{\max_{\omega}|M^{\rm orb}_{\rm odd}(\omega)|},
\end{equation}
evaluated over $0.5$--$5$~eV on initial screening meshes ($102^3$ for the cubic and $100^3$ for the hcp phases), coarser than the production meshes of Sec.~\ref{sec:bz}. For Tc, where two candidates yielded comparable residuals, the final choice was determined by Brillouin-zone convergence (Sec.~\ref{sec:bz}).

Mesh refinement can change the relative residuals of otherwise converged Wannier sets by up to a factor of three. We therefore treated candidates within a factor of three of the minimum $r_{\rm even}$ as comparable. Such alternatives occur in 18 phases. At the three photon energies tabulated in the main text, their orbital responses differ by $0.5$--$11\%$ of the selected set's peak magnitude over $0.5$--$5$~eV, with the largest variations in Zn, Ni, and Os. These differences measure sensitivity to the Wannier-window selection, rather than the total numerical error.

\begin{table}[t]
\caption{\label{tab:sm_windows} Selected Wannier parameters and diagnostics for each phase. Columns give the upper boundaries of the frozen and outer disentanglement windows relative to $E_{\rm F}$ (in eV), median band splitting of the interpolated ${\cal PT}$ doublets (in eV), helicity-even residual $r_{\rm even}$, and relative deviation of the Wannier set regenerated for the external terms (Sec.~\ref{sec:extterms}). The deviation is defined as the maximum difference over $1$--$3.5$~eV (on a $140^3$ $k$-mesh) between the orbital IFE of the regenerated set without external terms and the original result, expressed as a percentage of the peak original response in that interval. $^a$Regenerated in a different disentangled subspace. $^b$Original Wannier set retained. $^c$No regenerated set available, so external terms are omitted.}
\begin{center}\setlength{\tabcolsep}{8pt}
\begin{tabular}{llccccr}
\hline\hline
 & & $E_{\rm froz}$ & $E_{\rm win}$ & splitting & $r_{\rm even}$ ($10^{-4}$) & deviation (\%) \\
\hline
V   & bcc & $+10$ & $+40$ & $1.6\times10^{-10}$ & $12.8$ & $<0.01$ \\
Cr  & bcc & $+6$  & $+40$ & $3.2\times10^{-10}$ & $19.1$ & $<0.01$ \\
Mn  & bcc & $+6$  & $+40$ & $5.2\times10^{-7}$  & $8.2$  & $7.4^a$ \\
Fe  & bcc & $+10$ & $+40$ & $2.5\times10^{-10}$ & $4.2$  & $0.09$ \\
Nb  & bcc & $+6$  & $+40$ & $1.8\times10^{-9}$  & $1.4$  & $<0.01$ \\
Mo  & bcc & $+10$ & $+40$ & $2.9\times10^{-10}$ & $7.3$  & $<0.01$ \\
Ta  & bcc & $+10$ & $+30$ & $8.0\times10^{-11}$ & $2.1$  & $<0.01$ \\
W   & bcc & $+10$ & $+40$ & $1.1\times10^{-9}$  & $5.4$  & $<0.01$ \\
Ni  & fcc & $+6$  & $+40$ & $4.4\times10^{-10}$ & $15.6$ & $<0.01$ \\
Cu  & fcc & $+6$  & $+40$ & $3.5\times10^{-10}$ & $4.7$  & $<0.01$ \\
Rh  & fcc & $+15$ & $+60$ & $1.6\times10^{-6}$  & $3.1$  & $<0.01$ \\
Pd  & fcc & $+6$  & $+50.1$ & $1.5\times10^{-8}$ & $0.7$ & $<0.01$ \\
Ag  & fcc & $+10$ & $+44$ & $1.7\times10^{-9}$  & $1.5$  & $<0.01$ \\
Ir  & fcc & $+10$ & $+40$ & $4.8\times10^{-10}$ & $1.1$  & $<0.01$ \\
Pt  & fcc & $+10$ & $+30$ & $8.2\times10^{-11}$ & $0.8$  & $<0.01$ \\
Au  & fcc & $+3$  & $+40$ & $1.3\times10^{-7}$  & $0.3$  & --$^b$ \\
Sc  & hcp & $+5$  & $+20$ & $9.1\times10^{-9}$  & $11.3$ & $1.3$ \\
Ti  & hcp & $+3$  & $+25$ & $6.0\times10^{-10}$ & $5.5$  & $1.4$ \\
Co  & hcp & $+10$ & $+56.9$ & $4.8\times10^{-6}$ & $8.6$ & --$^c$ \\
Zn  & hcp & $+6$  & $+25$ & $4.3\times10^{-9}$  & $37.3$ & $0.11$ \\
Y   & hcp & $+6$  & $+25$ & $1.1\times10^{-7}$  & $9.0$  & $0.03$ \\
Zr  & hcp & $+6$  & $+25$ & $3.3\times10^{-5}$  & $16.8$ & $2.2$ \\
Tc  & hcp & $+8$  & $+28$ & $4.5\times10^{-8}$  & $28.0$ & $3.0$ \\
Ru  & hcp & $+11$ & $+37$ & $2.5\times10^{-5}$  & $3.3$  & $0.11$ \\
Cd  & hcp & $+6$  & $+30$ & $3.0\times10^{-8}$  & $6.6$  & $0.26$ \\
Hf  & hcp & $+10$ & $+25$ & $3.8\times10^{-8}$  & $2.3$  & $<0.01$ \\
Re  & hcp & $+10$ & $+30$ & $6.0\times10^{-9}$  & $0.8$  & $0.07$ \\
Os  & hcp & $+3$  & $+30$ & $9.3\times10^{-7}$  & $5.3$  & $1.1$ \\
Hg  & hcp & $+8$  & $+31$ & $6.7\times10^{-6}$  & $54.2$ & $0.13$ \\
\hline\hline
\end{tabular}
\end{center}
\end{table}

\section{Brillouin-zone convergence}\label{sec:bz}

We quantify the change between successive $k$-meshes $N$ and $N'$ as
\begin{equation}
\epsilon_N=
\frac{\max_{\hbar\omega\in W_{\rm opt}}
|M_{N'}(\omega)-M_N(\omega)|}
{\max_{\hbar\omega\in W_{\rm full}}
|M_{\rm ref}(\omega)|},
\end{equation}
where $W_{\rm opt}=[1.5,3.5]$~eV, $W_{\rm full}=[0.5,5]$~eV, and $M_{\rm ref}$ is the orbital response on the initial mesh. This measure quantifies spectral changes relative to a fixed peak magnitude, rather than the relative accuracy at each photon energy. A phase is considered converged when successive changes decrease monotonically and fall to $5\%$ or less.

\begin{figure*}[t]
\centering
\includegraphics[width=\textwidth]{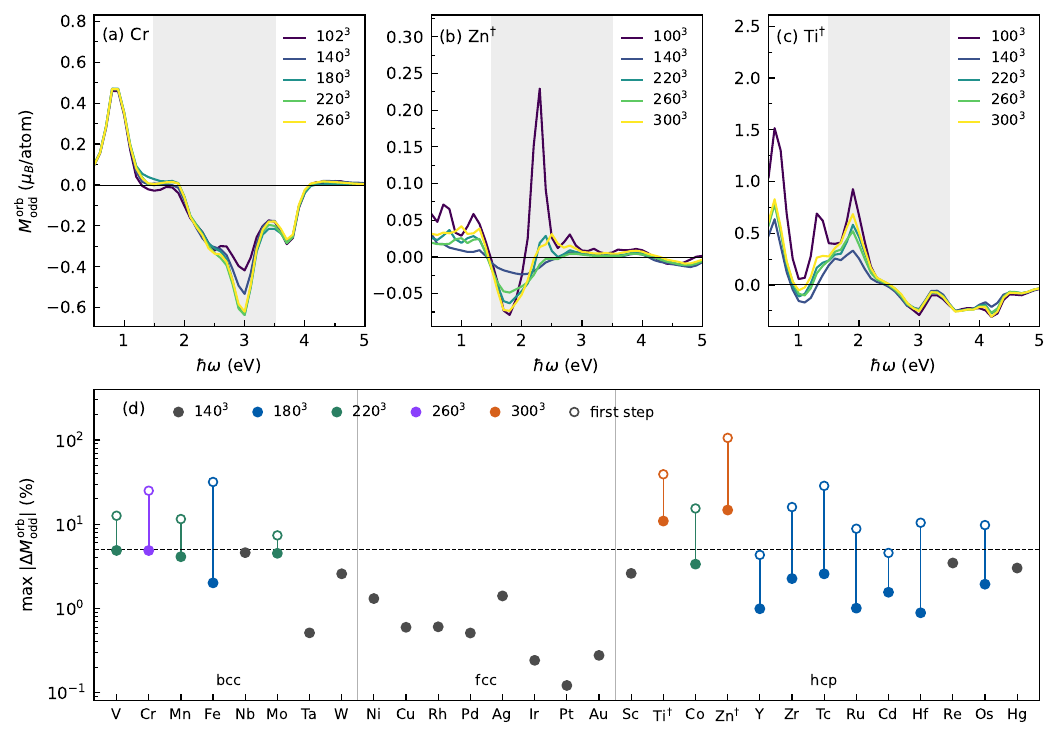}
\caption{\label{fig:kconv} Brillouin-zone convergence of the helicity-odd orbital IFE per atom. (a) bcc Cr from $102^3$ to $260^3$. (b) hcp Zn and (c) hcp Ti from $100^3$ to $300^3$. Shading indicates $1.5$--$3.5$~eV. (d) Maximum change over $1.5$--$3.5$~eV, in \% of the largest response of the first mesh over $0.5$--$5$~eV. Filled symbols give the final refinement step, colored by the final mesh; open symbols give the first step, from $102^3$ (bcc, fcc) or $100^3$ (hcp) to $140^3$, where it differs from the final step. The dashed line marks the $5\%$ criterion. $^{\dagger}$Unconverged. For Tc the first step uses the set selected by the helicity-even residual.}
\end{figure*}

As summarized in Fig.~\ref{fig:kconv}, all phases except Ti and Zn satisfy this criterion on the production meshes. If normalized instead to the peak response within $W_{\rm opt}$, the final step sizes of seven converged phases (Cr, Mn, Mo, Nb, Sc, Cd, and Re) lie between $5\%$ and $9\%$.

Because the criterion is defined relative to the spectral maximum, a small net moment or a ratio with a near-zero denominator can still shift noticeably in an otherwise converged spectrum. Table~\ref{tab:sm_final} lists the final-step changes of such quantities quoted in the main text; none exceeds $1.7\%$. The V mesh sequence omits the external terms, which were evaluated only on the final $220^3$ mesh and are therefore not bounded by that sequence. For Au at $\eta=0.025$~eV, refinement from $140^3$ to $200^3$ changes the orbital and spin responses by at most $1.1\%$ and $1.5\%$ of their respective peaks over $1.5$--$3.5$~eV.

Two material-specific checks further illustrate the role of $k$-space sampling. In Tc, the two Wannier sets with comparable residuals exhibit different mesh behavior: one converges by $180^3$, whereas the other still varies by $11\%$ at $260^3$, so we adopt the faster-converging set (which also has the smaller doublet splitting). In Cr, the mesh dependence is largely insensitive to finite-temperature Fermi smearing ($k_BT=25$~meV) and to modest changes of the degeneracy tolerance $\Delta$.

\subsection{Ti and Zn}

Ti and Zn remain unconverged through $360^3$ [Fig.~\ref{fig:kconv}(b,c) and Table~\ref{tab:tizn}], exhibiting nonmonotonic variations with mesh density and strong sensitivity to the $k$-grid offset (Table~\ref{tab:tizn}). To test the offset dependence, we compare three reduced-coordinate shifts: A$=(0.0051,0.0022,0.0074)$, used in all production calculations, B$=(0.314,0.627,0.184)$, and C$=(0.741,0.296,0.556)$. On every even mesh, offset A places a sampling plane within $5\times10^{-5}$ reciprocal-lattice units of the $k_z=\pi/c$ Brillouin-zone face.

Near this zone face, the Wannier-interpolated bands exhibit closely spaced doublets: on a $20\times20$ grid across $k_z=\pi/c$, $49\%$ of the gaps between neighboring doublets within $3$~eV of $E_{\rm F}$ lie below $10$~meV in Ti and $61\%$ in Zn, compared with fewer than $3\%$ on the other zone faces or on a generic interior plane. Such narrow avoided crossings produce sharp spectral features that are difficult to resolve with uniform sampling, pointing to a likely origin of the slow convergence. Increasing the degeneracy tolerance changes the response but does not consistently reduce its offset dependence (Table~\ref{tab:tizn}); resolving these features therefore requires improved Brillouin-zone sampling.

\begin{table}[t]
\caption{\label{tab:tizn} Diagnostic calculations for Ti and Zn. Orbital IFE at $1.55$ and $3.1$~eV in $10^{-3}\,\mu_B$ per atom. The change is the maximum difference from the $140^3$, $\Delta=10^{-3}$~eV, offset-A calculation over $1.5$--$3.5$~eV, in \% of the largest response of that calculation within $1.5$--$3.5$~eV. The offsets are defined in the text.}
\begin{center}\setlength{\tabcolsep}{8pt}
\begin{tabular}{llcrrrrrr}
\hline\hline
 & & & \multicolumn{3}{c}{Ti} & \multicolumn{3}{c}{Zn} \\
mesh & $\Delta$ (eV) & offset & $1.55$ & $3.1$ & change & $1.55$ & $3.1$ & change \\
\hline
$140^3$ & $10^{-3}$ & A & $222$ & $-151$ & -- & $-11.2$ & $4.2$ & -- \\
$140^3$ & $10^{-3}$ & B & $267$ & $-157$ & $68$ & $-12.5$ & $3.2$ & $167$ \\
$140^3$ & $10^{-3}$ & C & $310$ & $-161$ & $116$ & $-34.9$ & $13.7$ & $462$ \\
$300^3$ & $10^{-3}$ & A & $315$ & $-162$ & $107$ & $-30.7$ & $6.1$ & $227$ \\
$360^3$ & $10^{-3}$ & A & $292$ & $-162$ & $75$ & $-31.8$ & $5.5$ & $171$ \\
$140^3$ & $10^{-2}$ & A & $98$ & $-218$ & $37$ & $-10.6$ & $4.3$ & $3$ \\
$140^3$ & $10^{-2}$ & B & $96$ & $-213$ & $47$ & $-11.8$ & $3.0$ & $85$ \\
$220^3$ & $10^{-2}$ & A & $100$ & $-215$ & $46$ & $-22.2$ & $3.0$ & $157$ \\
$220^3$ & $10^{-2}$ & B & $56$ & $-209$ & $58$ & $-38.1$ & $13.8$ & $363$ \\
\hline\hline
\end{tabular}
\end{center}
\end{table}

\begin{table}[t]
\caption{\label{tab:sm_final} Change over the final mesh step of values quoted in the main text. Moments are in $10^{-3}\,\mu_B$ per atom, interpolated to the quoted photon energy. The ratio is $|M^{\rm orb}_{\rm odd}/M^{\rm spin}_{\rm odd}|$. ``ext'' denotes calculations with the external terms; the V sequence omits them.}
\begin{center}\setlength{\tabcolsep}{8pt}
\begin{tabular}{llcrrr}
\hline\hline
quantity & $\hbar\omega$ (eV) & mesh step & coarse & fine & change \\
\hline
Pt (ext), $M^{\rm orb}_{\rm odd}$ & $1.55$ & $140^3\to180^3$ & $-52.20$ & $-52.18$ & $0.04\%$ \\
Pt (ext), $M^{\rm orb}_{\rm odd}$ & $2.5$ & $140^3\to180^3$ & $-8.35$ & $-8.46$ & $1.3\%$ \\
Pt (ext), ratio & $2.5$ & $140^3\to180^3$ & $3.49$ & $3.54$ & $1.2\%$ \\
V, ratio & $2.5$ & $140^3\to220^3$ & $2685$ & $2731$ & $1.7\%$ \\
W, no SOC (ext), $M^{\rm orb}_{\rm odd}$ & $1.55$ & $100^3\to140^3$ & $169.2$ & $169.4$ & $0.1\%$ \\
W, no SOC (ext), $M^{\rm orb}_{\rm odd}$ & $2.5$ & $100^3\to140^3$ & $47.10$ & $47.07$ & $0.1\%$ \\
\hline\hline
\end{tabular}
\end{center}
\end{table}

\section{External Wannier terms}\label{sec:extterms}

External Wannier terms account for contributions from states outside the disentangled Wannier manifold~\cite{Lopez2012}. We evaluated the required matrix elements $\braket{u_{\bm k+\bm b_1}\vert{}H_{\bm k}\vert{}u_{\bm k+\bm b_2}}$ with Quantum {\small ESPRESSO}~\cite{Giannozzi2017}, using the original electronic-structure inputs and Wannier windows. Table~\ref{tab:sm_windows} quantifies the changes introduced by regenerating the Wannier sets. For Co, no regenerated set preserved the ${\cal PT}$ doublets, so external terms are omitted.

Table~\ref{tab:sm_ext} compares the orbital responses computed with and without these external terms. The dominant shifts occur in the self-rotation component and can strongly alter the net orbital moment where it relies on near-cancellation with the itinerant term. In contrast, the median relative change of the itinerant contribution over $1$--$3.5$~eV is only $0.2$--$6\%$, except in Ni ($11\%$) and Ag ($23\%$). Where the comparison uses different original and regenerated Wannier sets, the difference includes both the external-term correction and the change in Wannier representation (Table~\ref{tab:sm_ext}). Finally, except for the Pt and W convergence checks in Table~\ref{tab:sm_final} (which vary by at most $1.3\%$ across the final mesh refinement step), all external terms were evaluated on the final production mesh.

\begin{table}[t]
\caption{\label{tab:sm_ext} Orbital IFE ($10^{-3}\,\mu_B$ per atom) without (w/o) and with external terms on the production mesh $k^3$, at $\hbar\omega=1.58$~eV (the computed point nearest $1.55$~eV) and $2.5$~eV. For $k=140$ the w/o values are from the regenerated set, otherwise from the original set, so the difference also contains the deviation of Table~\ref{tab:sm_windows}. $^{\dagger}$Unconverged. Co (no regenerated set) is omitted.}
\setlength{\tabcolsep}{5.5pt}
\centering
\begin{tabular}{lr|rrrrrr||rrrrrr}
\hline\hline
 & & \multicolumn{6}{c||}{$\hbar\omega=1.58$~eV} & \multicolumn{6}{c}{$\hbar\omega=2.5$~eV} \\
 & & \multicolumn{2}{c}{self-rotation} & \multicolumn{2}{c}{itinerant} & \multicolumn{2}{c||}{total} & \multicolumn{2}{c}{self-rotation} & \multicolumn{2}{c}{itinerant} & \multicolumn{2}{c}{total} \\
 & $k$ & w/o & with & w/o & with & w/o & with & w/o & with & w/o & with & w/o & with \\
\hline
V & 220 & $-$0.8 & 16.8 & $-$123.8 & $-$122.4 & $-$124.6 & $-$105.5 & 4.0 & 31.5 & $-$280.9 & $-$278.8 & $-$276.9 & $-$247.3 \\
Cr & 260 & 16.5 & 47.1 & $-$8.8 & $-$6.7 & 7.6 & 40.4 & 5.1 & 28.8 & $-$340.8 & $-$339.2 & $-$335.8 & $-$310.5 \\
Mn & 220 & 4.7 & 37.8 & 3.6 & $-$0.7 & 8.3 & 37.0 & 8.7 & 32.3 & $-$266.8 & $-$275.6 & $-$258.1 & $-$243.3 \\
Fe & 180 & 5.5 & 38.6 & $-$65.4 & $-$65.2 & $-$59.9 & $-$26.6 & $-$9.0 & $-$7.9 & $-$183.5 & $-$183.6 & $-$192.5 & $-$191.5 \\
Nb & 140 & $-$10.7 & $-$4.4 & $-$109.3 & $-$105.5 & $-$120.0 & $-$109.9 & $-$3.5 & 8.5 & 210.9 & 214.5 & 207.4 & 223.0 \\
Mo & 220 & $-$25.4 & $-$30.1 & 458.4 & 463.0 & 433.0 & 433.0 & 2.4 & 14.2 & $-$47.6 & $-$43.8 & $-$45.2 & $-$29.6 \\
Ta & 140 & 11.0 & 24.7 & $-$125.7 & $-$120.7 & $-$114.7 & $-$96.0 & $-$8.7 & $-$8.5 & $-$2.6 & 1.7 & $-$11.4 & $-$6.8 \\
W & 140 & $-$19.6 & $-$118.8 & 403.6 & 409.6 & 384.0 & 290.8 & $-$54.4 & $-$97.9 & 141.9 & 146.8 & 87.5 & 48.9 \\
Ni & 140 & $-$4.6 & $-$9.1 & $-$10.4 & $-$11.1 & $-$15.0 & $-$20.2 & $-$1.3 & $-$3.1 & $-$12.3 & $-$12.7 & $-$13.7 & $-$15.8 \\
Cu & 140 & $-$8.0 & $-$18.0 & 26.5 & 25.4 & 18.5 & 7.5 & $-$6.0 & $-$7.0 & 67.3 & 66.7 & 61.3 & 59.7 \\
Rh & 140 & 1.4 & 11.7 & $-$42.5 & $-$42.0 & $-$41.1 & $-$30.3 & $-$3.7 & $-$2.3 & $-$186.0 & $-$185.9 & $-$189.7 & $-$188.2 \\
Pd & 140 & $-$29.0 & $-$16.8 & 36.5 & 34.9 & 7.5 & 18.1 & $-$14.7 & $-$13.6 & $-$34.1 & $-$34.9 & $-$48.7 & $-$48.5 \\
Ag & 140 & $-$2.6 & $-$6.6 & $-$4.3 & $-$5.3 & $-$6.8 & $-$11.9 & $-$2.4 & $-$5.2 & 0.0 & $-$0.7 & $-$2.4 & $-$6.0 \\
Ir & 140 & 105.8 & 168.7 & $-$184.6 & $-$183.5 & $-$78.7 & $-$14.7 & 61.1 & 94.8 & $-$138.9 & $-$137.8 & $-$77.8 & $-$42.9 \\
Pt & 140 & 117.3 & 235.3 & $-$289.3 & $-$290.1 & $-$172.1 & $-$54.9 & 35.1 & 57.2 & $-$65.3 & $-$65.6 & $-$30.2 & $-$8.4 \\
Au & 140 & $-$8.4 & $-$7.5 & 43.9 & 41.3 & 35.5 & 33.8 & 0.0 & 6.6 & 140.7 & 138.7 & 140.7 & 145.4 \\
Sc & 140 & 21.6 & $-$81.3 & $-$562.0 & $-$565.1 & $-$540.4 & $-$646.4 & 6.6 & 16.1 & 58.0 & 59.7 & 64.5 & 75.8 \\
Ti$^{\dagger}$ & 300 & $-$5.9 & $-$21.3 & 344.7 & 347.3 & 338.8 & 326.0 & 5.0 & 4.7 & 1.6 & 3.5 & 6.6 & 8.2 \\
Zn$^{\dagger}$ & 300 & $-$3.4 & $-$5.6 & $-$36.5 & $-$36.8 & $-$39.9 & $-$42.4 & 2.1 & 2.6 & 29.1 & 29.0 & 31.2 & 31.6 \\
Y & 180 & 52.1 & $-$47.6 & 179.3 & 168.8 & 231.4 & 121.1 & 18.0 & 21.0 & $-$20.8 & $-$18.3 & $-$2.9 & 2.7 \\
Zr & 180 & 48.9 & 53.4 & 193.7 & 194.4 & 242.6 & 247.8 & 16.0 & 25.8 & 97.0 & 100.1 & 113.0 & 125.9 \\
Tc & 180 & $-$33.7 & $-$39.2 & $-$178.4 & $-$173.6 & $-$212.1 & $-$212.8 & 10.8 & 13.1 & 530.0 & 531.9 & 540.7 & 545.0 \\
Ru & 180 & 41.5 & 40.5 & $-$772.5 & $-$772.6 & $-$731.1 & $-$732.1 & $-$26.9 & $-$73.6 & 543.7 & 546.3 & 516.8 & 472.7 \\
Cd & 180 & $-$3.3 & $-$3.5 & $-$33.4 & $-$33.7 & $-$36.6 & $-$37.3 & 1.9 & 2.9 & $-$98.9 & $-$99.3 & $-$97.1 & $-$96.4 \\
Hf & 180 & 116.5 & 38.7 & 413.3 & 404.2 & 529.8 & 442.9 & $-$31.0 & $-$72.9 & 616.1 & 613.5 & 585.1 & 540.6 \\
Re & 140 & $-$33.9 & $-$71.3 & $-$64.0 & $-$59.4 & $-$97.9 & $-$130.7 & $-$19.2 & $-$43.8 & 28.5 & 33.0 & 9.3 & $-$10.8 \\
Os & 180 & 32.6 & 36.4 & $-$80.0 & $-$74.7 & $-$47.5 & $-$38.3 & 82.1 & 75.9 & $-$463.8 & $-$453.4 & $-$381.7 & $-$377.5 \\
Hg & 140 & 10.5 & 18.3 & 10.4 & 11.4 & 20.8 & 29.7 & 8.3 & 8.1 & $-$14.1 & $-$14.4 & $-$5.8 & $-$6.3 \\
\hline\hline
\end{tabular}
\end{table}

\section{Additional analysis of the optical response}\label{sec:decomp}

\subsection{Moments per absorbed photon}\label{sec:perphoton}

The moments per absorbed photon, Eq.~(16) of the main text, were evaluated on $140^3$ meshes with a photon-energy spacing of $0.05$~eV over $0.6$--$5$~eV. Population contributions within each degenerate subspace were evaluated as traces. For the orbital response, we quantify electron--hole cancellation by $|\braket{\Delta m}|/(|\braket{m_e}|+|\braket{m_h}|)$, where $\Delta m=m_e+m_h$ and $m_h=-m_v$. The ratio equals unity when the two moments reinforce. Its median over the sampled photon energies is $1.00$ in Au, Pt, and Nb and $0.86$ in Cu, where the hole moment dominates.

\subsection{W and Pt without spin--orbit coupling}\label{sec:socoff}

Without spin--orbit coupling, at $1.55$~eV, the itinerant part of the W response decreases from $0.375$ to $0.214\,\mu_B$ per atom and the opposing self-rotation from $0.112$ to $0.044\,\mu_B$ in magnitude. In Pt the self-rotation decreases from $+0.251$ to $+0.007\,\mu_B$, and the itinerant part changes from $-0.304$ to $+0.014\,\mu_B$.

The alternative-weight test replaces $\Ebar_{nm}$ in the itinerant weight of the inter-group elements by $\min(E_n,E_m)$ or $\max(E_n,E_m)$, leaving the self-rotation and the band-diagonal and intra-group elements unchanged, on the same $140^3$ mesh. The W response changes from $0.169$ to $0.206$ (minimum) and $0.133\,\mu_B$ per atom (maximum) at $1.55$~eV, and from $0.047$ to $0.050$ and $0.044\,\mu_B$ at $2.5$~eV.

At $1.55$~eV the change comes mainly from the electron--hole coherences, about $\pm17\%$ of the total; coherences within the occupied and within the empty manifolds change by at most $\pm4\%$, because their resonant enhancement is strongest for splittings comparable to or smaller than $\eta$, where the alternative weights differ from $\Ebar_{nm}$ by at most half the splitting. At $2.5$~eV the small net change does not reflect small changes of the components: the within-manifold blocks change by about $\mp11\%$ of the total and the electron--hole block by $\pm17\%$, and the two partly cancel.

\section{Material trends and reference sensitivity}\label{sec:trends}

\begin{figure}[t]
\centering
\includegraphics[width=\textwidth]{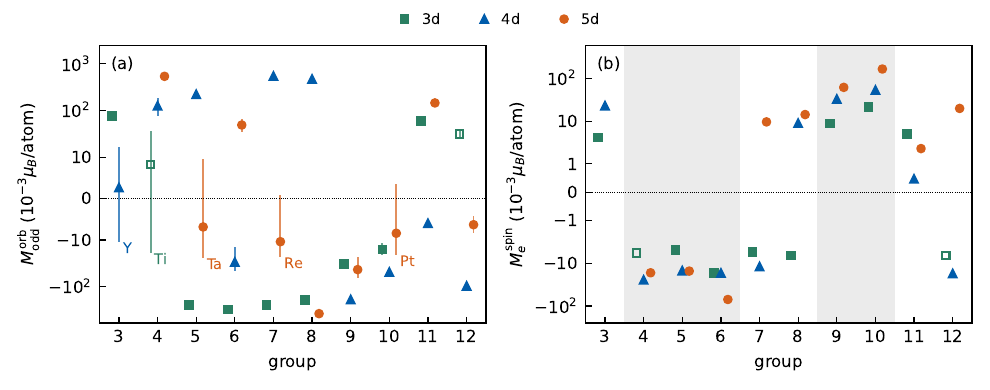}
\caption{\label{fig:smtrends} (a) Helicity-odd orbital IFE at $2.5$~eV versus group number. Bars show the range spanned by a $\pm0.1$~eV shift of the reference $\mu$ at fixed driven density matrix, $M^{\rm orb}_{\rm odd}\pm(0.1~{\rm eV})\,dM^{\rm orb}_{\rm odd}/d\mu$ (Table~I of the main text); labeled phases change sign within this range. (b) Spin moment of the electron block, $M^{\rm spin}_e$, at $1.55$~eV. Shading marks groups 4--6 and 9--10. Open symbols denote the unconverged Ti and Zn estimates. Both vertical axes are logarithmic outside $\pm10\times10^{-3}\,\mu_B$ per atom (a) and $\pm1\times10^{-3}\,\mu_B$ per atom (b) and linear within.}
\end{figure}

All rank correlations reported below are evaluated using response magnitudes. Among the structural and chemical descriptors examined—atomic number $Z$, group number, period, and lattice type—group number exhibits the strongest correlation with the peak orbital response $\max\vert{}M^{\rm orb}_{\rm odd}\vert{}$ over $1.5$--$3.5$~eV, yielding a Spearman rank correlation of $-0.70$ excluding Ti and Zn (and $-0.71$ when they are included).

At $2.5$~eV, the correlations are much weaker [Fig.~\ref{fig:smtrends}(a)], with rank correlations for $\vert{}M^{\rm orb}_{\rm odd}\vert{}$ dropping to $-0.17$, $-0.18$, and $-0.12$ against $Z$, group number, and period, respectively. Furthermore, the signed orbital responses across different periods have opposite signs within five of the ten groups (excluding Zn, whose sign remains unresolved). In contrast, the fixed-energy spin response $\vert{}M^{\rm spin}_{\rm odd}\vert{}$ at $2.5$~eV tracks $Z$ (rank correlation $0.62$), so that the orbital-to-spin ratio $\vert{}M^{\rm orb}_{\rm odd}/M^{\rm spin}_{\rm odd}\vert{}$ decreases with $Z$ ($-0.68$).

Across all three transition-metal rows, the electron-block spin moment is negative in groups 4--6 and positive in groups 9--10 [Fig.~\ref{fig:smtrends}(b)], mirroring the behavior of both the spin Hall conductivity~\cite{Tanaka2008,Morota2011} and the electron contribution to the spin IFE~\cite{Mishra2025}.

Shifting the reference chemical potential by $0.1$~eV alters the $2.5$~eV orbital response by less than $10\%$ in $17$ phases. The same shift reverses the sign of the small net responses---all below $0.011\,\mu_B$ per atom in magnitude---in four converged phases (Ta, Pt, Re, and Y) as well as the unconverged Ti estimate, occurring when $\mu$ is raised in Ta and Pt and lowered in Re, Y, and Ti. These variations test sensitivity to the reference energy; they do not model physical doping or a self-consistent shift of the chemical potential.

\bibliography{pap}